\documentclass[twocolumn,twocolappendix,]{aastex631}
\usepackage{amsmath}
\usepackage{xfrac}
\graphicspath{{./}{Figures/}}
\usepackage{tikz}
\usepackage{array}
\usepackage{tabularx}

\begin{document}

\title{Evolution of Thermal and Cumulative Nonthermal Energy in Solar Flares}
\shorttitle{Evolution of thermal and non-thermal energy}
\shortauthors{Roy et al.}

\author[0000-0003-2215-7810]{Soumya Roy}
\affil{Harvard-Smithsonian Center for Astrophysics, 60 Garden Street, Cambridge, MA 02138, USA}
\affil{Inter-University Centre for Astronomy and Astrophysics, Post Bag 4, Ganeshkhind, Pune 411007}
\affil{Manipal Centre for Natural Sciences, Manipal Academy of Higher Education, Karnataka, Manipal 576104, India}
\affil{Physical Research Laboratory, Navrangpura, Ahmedabad, Gujarat-380 009, India}
\author[0000-0002-0945-8996]{Sophie Musset}
\affil{European Space Research and Technology Centre: Noordwijk, South Holland, NL}
\author[0000-0002-6903-6832]{Katharine K. Reeves}
\affil{Harvard-Smithsonian Center for Astrophysics, 60 Garden Street, Cambridge, MA 02138, USA}
\author[0000-0003-1689-6254]{Durgesh Tripathi}
\affil{Inter-University Centre for Astronomy and Astrophysics, Post Bag 4, Ganeshkhind, Pune 411007}
\author[0000-0002-4103-6101]{Christopher S. Moore}
\affil{Harvard-Smithsonian Center for Astrophysics, 60 Garden Street, Cambridge, MA 02138, USA}

\correspondingauthor{Soumya Roy}
\email{soumyaroy@prl.res.in}

\begin{abstract}

The time evolution of thermal and nonthermal energy during solar flares provides valuable insights into the underlying mechanisms. Here, we examine two solar flares: an X-class event on 2021 October 28 and an M-class event on 2020 November 29. We aim to understand the dynamical evolution of their energetics throughout their evolution. We utilise data collected from various sources, including the Atmospheric Imaging Assembly on board the Solar DYnamics Observatory~(SDO/AIA), the X-ray Telescope on board the Hinode~(Hinode/XRT), the Solar Ultraviolet Imager on board the GOES~(GOES/SUVI), the X-ray Sensor onboard the GOES~(GOES/XRS), and the Spectrometer/Telescope for Imaging X-rays~(STIX) on board the Solar Orbiter. We employ the differential emission measure technique to infer thermal energy over time. Combining AIA and STEREO-A observations, we accurately determine the volume of the flare arcade, a crucial parameter for estimating thermal energy. Additionally, we use spectra from STIX to estimate the cumulative nonthermal energy component. Our analysis highlights the importance of precise volume estimation as a function of time, as variations in volume can significantly impact thermal energy estimates. For the M-class event, with the footpoints occulted behind the limb, we focus on the thermal structure of the supra-arcade fan, comparing it to the overall thermal evolution of the event. We find that the decrease in thermal energy within the fan occurs at a slower rate than in the flare loops, suggesting a distinct heating mechanism within the fan. We also compare the evolution of the thermal energy of the fan with the hard X-ray light curve from the loop-top source, observed via the Fermi Gamma-ray Burst Monitor~(Fermi/GBM). This study emphasizes the importance of high-resolution imaging across various wavelengths and perspectives for a comprehensive understanding of solar flare energetics.

\end{abstract}


\section{Introduction} \label{sec:intro}

Solar flares are the most energetic manifestations of solar magnetic activity. They result from the rapid release of magnetic free energy stored in the coronal field through processes such as magnetic reconnection, and appear observationally as localized, transient brightening and heating of plasma to temperatures well above the ambient corona. Flares are characterized by the full disk integrated peak soft X-ray flux observed by the X-ray sensor ob-baord GOES\citep[{\it GOES}/XRS,][]{xrs} (``GOES class''). The various components of the flare manifest in different wavelengths of the electromagnetic spectrum. The flare arcade and the fan exhibit emission from the thermal plasma, while the majority of the nonthermal energy is radiated from the footpoints \citep{benz17}. The hot coronal plasma exhibited by flares is generally attributed to chromospheric evaporation, heated by the collisions of the flare-accelerated electrons in the impulsive phase \citep[][and the references therein]{fletcher11} or by the propagation of the thermal conduction front created by the temperature gradient between the chromosphere and the corona \citep[][and the references therein]{branon14}. There is also strong evidence that the plasma might be directly heated in the corona in some cases \citep[e.g.,][]{longcope11, reeves17}. 

There have been several works \citep{stosire07,emslie12,inglis14,warmuth16a,warmuth16b,ash17} that study the partition between the thermal and nonthermal energies in flares, which holds key insight into the relevant underlying physical processes in the flares. The results have been contradictory, and there is no consensus on whether nonthermal energetic electrons have enough energy to power the observed thermal energy component of C-class or weaker flares. For a detailed review and comparison of recent statistical studies on various aspects of the flare energetics please refer to \cite{warmuth_thermal-nonthermal_2020}. These studies usually use peak thermal energy inferred from GOES observations as a representative of the bulk thermal output of the flares. While the peak thermal energy is a fair representation of the bulk thermal output of the flare, identifying subtle differences in the heating mechanisms at play at different stages of the flares requires a quantification of the thermal energy as a function of time.

There are several studies \citep{hilarie05,caspi10} that estimate the thermal energy as a function of time. The thermal energy of the flares is defined as 
\begin{equation}
U_{Th}~\simeq~3n_{e}k_{B}TVf,
\end{equation} \label{eq:t_eneg_1}
 where $n_{e}$ is the electron number density of the flaring plasma, $k_{B}$ is the Boltzmann constant, $V$ is the volume of the flaring plasma, $f$ is the volume filling factor, and $T$ is the instantaneous temperature. One of the key challenges in characterizing the flares' thermal energy is determining the volume. 

\cite{li23} used the $\frac{1}{e^{2}}$ contour of the soft X-ray emitting region to identify the flare area $A$, which was subsequently used to estimate the volume, $V\sim A^{\frac{3}{2}}$. \cite{zhang19} used a similar method, using the intensity threshold on the Atmospheric Imaging Assembly~(AIA) 131~{\AA} observation, to estimate the flare area ($A$). \cite{hilarie05} also used $V~=~A^{\frac{3}{2}}$ with Reuven Ramaty High Energy Solar Spectroscopic Imager~ \citep[{RHESSI},][]{rhessi} soft X-ray images to estimate the lower limit of the volume. They used RHESSI hard X-ray imaging to estimate the distance between two footpoints. Assuming a perfect ``arc-shaped" loop, they calculated the upper estimate of the volume and concluded that one of the largest sources of uncertainty in determining the thermal energy arises from the uncertainty in the filling factors, while energy losses over long accumulation time can be equally relevant in this aspect.

\cite{hilarie05} also estimated the evolution of cumulative nonthermal energy injected by the electrons by assuming a thick-target model \citep{brown71} and fitting the RHESSI spectrum of the events. They found that the nonthermal cumulative energy was larger than the thermal component of the flare for most of the duration of the flare. This is expected as radiative cooling significantly lowers the temperature of the flare arcade as the flare evolves. They also deduced that during the early impulsive phase, the cumulative nonthermal energy could be lower than the thermal energy, depending on the estimates used for the flaring plasma volume. 

The filling factor `\textit{f}' quantifies the fraction of the apparent volume that is filled with the plasma of a specific temperature. It might also hold information about the geometric projection effects of the real volume into the apparent projected volume that is observed. Due to the highly multithermal nature of the flaring plasma and rapidly changing volume during the rise phase of the flare, it is challenging to define a filling factor that describes the plasma volume across the evolution of the flare.

\cite{caspi10} studied superhot flares from RHESSI observations. The thermal sources were observed to be roughly elliptical throughout the duration of the flare. They used a 50\% intensity contour of cleaned RHESSI images to estimate the semi-major $(a)$ and semi-minor axis $(b)$ length of the source. The volume $V=\frac{4}{3}Ab$ was inferred from the area assuming that the line~of~sight~(LoS) was equal to the shorter dimension, where $A=\pi ab$ is the projected area of the source.  The two temperature components from the RHESSI spectral fit were assigned a volume $V/2$ each to estimate the total thermal energy. In all of these cases, the assumption of symmetrical expansion of the flare arcade volume is useful because the thermal energy was estimated from a spectra obtained by integrating multiple pixels. There is no reliable way to address the spatially varying multithermal nature of the flaring plasma in these cases. 

In addition to the bulk thermal plasma in the flare loop, some flares exhibit other hot components for which the heating mechanism could be completely different. For example, \citet{longcope11} suggested that a superhot plasma component in flares is directly heated in the corona in some large solar flares. Sustained temperatures in supra-arcade fans in flares have been hypothesized to be caused by supra-arcade downflows \citep[e.g.,][]{reeves17}, suppression of conduction by turbulence \citep[e.g.,][]{xie23} or global compression from reconnection inflows \citep[e.g.,][]{reeves19}. These processes are distinctly different from chromospheric evaporation, which is characterized by the development of the hard X-ray footpoints and the increasing intensity of soft X-ray and EUV-emitting plasma as the loops fill up.

\begin{figure*}
    \centering
    \includegraphics[trim={0cm 0.5cm 1.2cm 0.5cm},clip,width=\textwidth]{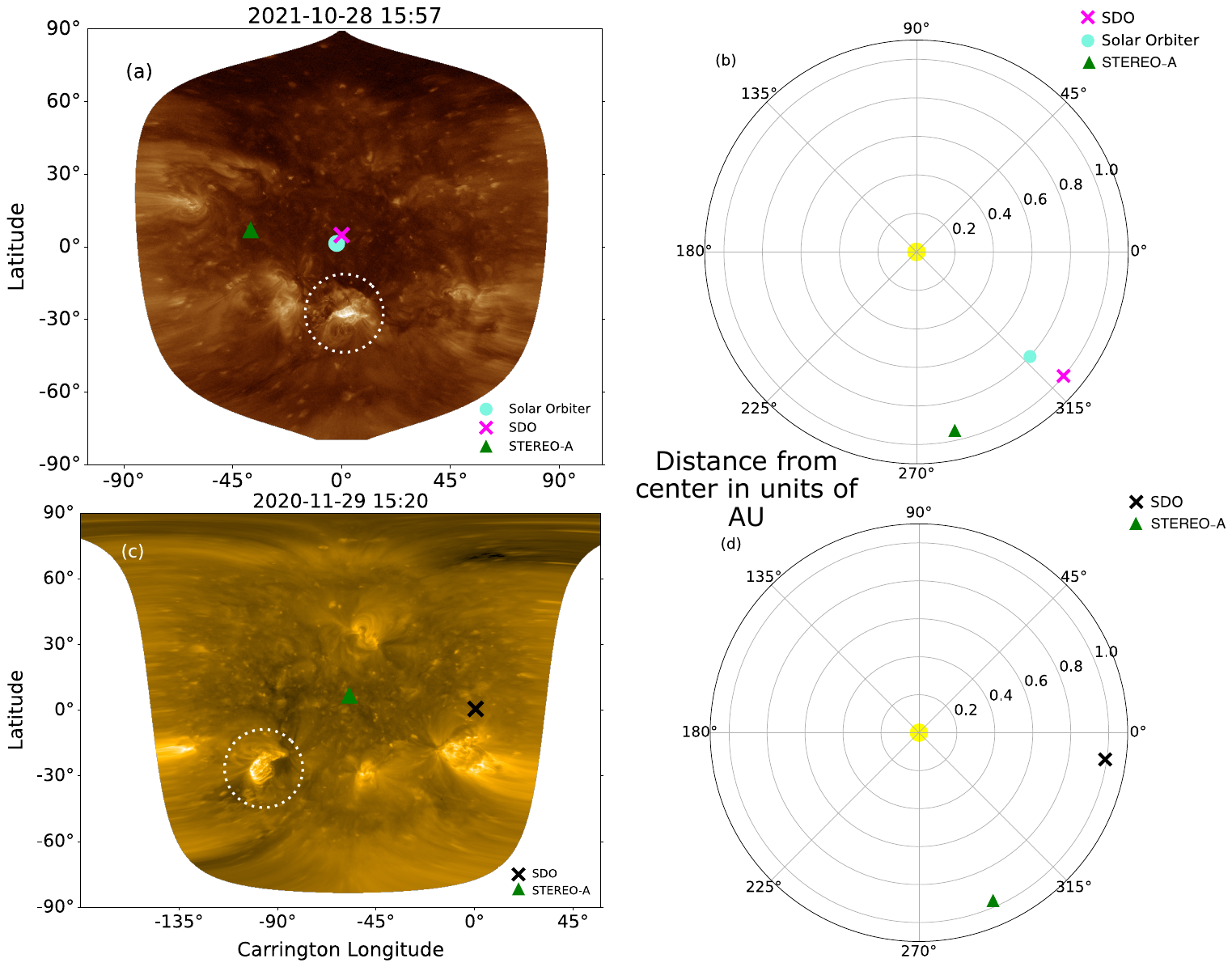}
    \caption{Position of various instruments during the flares. AIA 193~{\AA} observations during 2021 Oct 28 (panel a) and EUVI 171~{\AA} observation during 2020 Nov 29 (panel c) in Heliographic Stonyhurst (HGS) coordinates. The two flares studied here are enclosed by white dotted circles. The projected positions of {\it Solar Orbiter}, {\it SDO} and {\it STEREO-A} are marked as labelled. Positions of various spacecraft projected onto the Heliocentric Inertial (HCI) frame for the for 2021 Oct 28 (panel c) and 2020 Nov 29 (panel d), as labelled.}
    \label{fig:sc_pos}
\end{figure*}

\begin{table*}
    \centering
    \renewcommand{\arraystretch}{1.3}
    \begin{tabular*}{\textwidth}{@{\extracolsep{\fill}}ccc@{}}
    \hline\hline
    Instruments & Details & Flares \\
    \hline

    \parbox[t]{0.15\textwidth}{SDO/AIA} &
    \parbox[t]{0.62\textwidth}{\centering
    0.6 \arcsec/pix. Used for estimating the thermal properties;
    temperature coverage $5 < \log(T) < 7.5$} &
    \parbox[t]{0.15\textwidth}{\centering
    28 October, 2021 and 29 November, 2020} \\
    \hline

    \parbox[t]{0.15\textwidth}{GOES/SUVI} &
    \parbox[t]{0.62\textwidth}{\centering
    2.5 \arcsec/pix. Has similar temperature response as AIA.
    Used for replacing saturated AIA frames in DEM estimation} &
    \parbox[t]{0.15\textwidth}{\centering
    28 October, 2021 and 29 November, 2020} \\
    \hline

    \parbox[t]{0.15\textwidth}{Hinode/XRT} &
    \parbox[t]{0.62\textwidth}{\centering
    1 \arcsec/pix. Used simultaneously with AIA data in estimation
    of thermal properties. Temperature coverage
    $6.1 < \log(T) < 7.5$, provides better constraints on the
    higher temperature end} &
    \parbox[t]{0.15\textwidth}{\centering
    29 November, 2020} \\
    \hline

    \parbox[t]{0.15\textwidth}{STEREO-A/EUVI} &
    \parbox[t]{0.62\textwidth}{\centering
    1.6 \arcsec/pix. Used for estimating the geometry of the arcade.
    171 and 195 \AA\ observations are used with AIA 171 and 193 \AA} &
    \parbox[t]{0.15\textwidth}{\centering
    28 October, 2021 and 29 November, 2020} \\
    \hline

    \parbox[t]{0.15\textwidth}{SO/STIX} &
    \parbox[t]{0.62\textwidth}{\centering
    X-ray imaging and spectroscopy in the 4--150 keV range.
    Soft X-ray imaging used for calculating the area of the flare.
    Spectra used for constraining thermal and non-thermal properties} &
    \parbox[t]{0.15\textwidth}{\centering
    28 October, 2021} \\
    \hline

    \parbox[t]{0.15\textwidth}{GOES/XRS} &
    \parbox[t]{0.62\textwidth}{\centering
    Continuous full-disk integrated soft X-ray light curve.
    Used for estimating the bulk thermal properties of the flare} &
    \parbox[t]{0.15\textwidth}{\centering
    28 October, 2021 and 29 November, 2020} \\
    \hline\hline

    \end{tabular*}
    \caption{List of the various instruments with their relevant specifications that were used for the analysis of the specific flares.}
    \label{tab:data}
\end{table*}

Here we study the evolution of the thermal energy of two flares, viz. M class and X class. We use existing tools and observations of the same region on the Sun from different vantage points to calculate the volume of the flaring plasma more accurately. We show that a better estimate of the plasma volume, compared to a constant volume as a function of time or a volume estimated from the imaging observations, affects the estimate of the thermal energy and has implications towards the energy budget of the flare. We also calculate the cumulative non-thermal energy deposited by the non-thermal electrons and compare it with our thermal energy estimates for the flare observed on 2021 28 October. In \S\ref{sec:obs} we discuss the observations used in this paper and the details of our analysis. We discuss our method for calculating the thermal energy in \S\ref{sec:therm}. In \S\ref{sec:non-therm}, we describe our method of volume estimation and cumulative nonthermal energy estimation. We discuss the results in \S\ref{res}.

\section{Observations and Data Analysis}\label{sec:obs}

We study the two flares observed on 2021 October 28 (X class) and  2020 November 29 (M class) observed on the disk center and limb of the Sun, respectively, from the perspective of AIA on board the Solar Dynamics Observatory~\citep[SDO/AIA,][]{sdo,aia}. For this study, we primarily use the observations from AIA, the Extreme Ultraviolet Imager on board Solar Terrestrial Relations Observatory-A~\citep[STEREO-A/EUVI,][]{stereo,euvi}, the Fermi Gamma-ray Burst Monitor~\citep[Fermi/GBM][]{fermi} and the Solar Ultraviolet Imager onboard GOES~\citep[GOES/SUVI,][]{suvi}, along with imaging from the Spectrometer/Telescope for Imaging X-rays onboard Solar Orbiter \citep[SO/STIX,][]{so,stix,stix1}, the X-Ray Telescope onboard Hinode~\citep[Hinode/XRT,][]{xrt} and the X-Ray Sensor onboard GOES \citep[GOES/XRS,][]{xrs}. For the relevant specification of the instruments used, refer to Table~\ref{tab:data}.

The positions of various spacecraft with respect to the flares' location on the solar disk are illustrated in Fig.~\ref{fig:sc_pos}. The AIA 193 {\AA} observation of the 2021 October 28 flare is projected to heliographic stonyhurst (HGS) coordinates in Fig.~\ref{fig:sc_pos}.a with the positions of SDO~(magenta cross), SO~(cyan circle) and  STEREO-A~(green triangle) marked. The flare is marked with a white dotted circle. The relative separation between the spacecraft shows the difference in the polar angle (vertical axis in Fig.~\ref{fig:sc_pos}.a) and azimuthal angle (horizontal axis in Fig.~\ref{fig:sc_pos}.a) introduced due to the difference in vantages. The positions of the spacecraft projected onto the heliocentric intertial (HCI) frame for the 2021 October 28 event are plotted in Fig.~\ref{fig:sc_pos}.b. The relative separation between the spacecraft shows the difference in azimuthal angle and the distance from the sun (distance from the center radially outward in Fig.~\ref{fig:sc_pos}.b). We show the same for the 2021 November 29 flare in Fig.~\ref{fig:sc_pos}.c and d, with STEREO-A/EUVI 171 {\AA} emission projected to HGS and positions of the various spacecraft projected to HCI coordinates.

\subsection{X Flare on 2021 October 28}\label{sec:x1-obs}

The X1 flare occurred on 2021 October 28~(SOL2021-10-28T15:35) near $\sim~[0\arcsec,-500\arcsec]$ solar coordinates as seen from AIA. The flare was observed by SDO/AIA, STEREO-A/EUVI, GOES/SUVI, and XRT, along with GOES/XRS and STIX observations. AIA observations provide imaging with 94, 131, 193, 171, 211, and 335 {\AA} passbands, which are relevant for calculating the differential emission measure~(DEM) and inferring the thermal energy. SUVI provides imaging with similar wavelengths as AIA, 94, 131, 171, 195 and 284~{\AA}, while STEREO-A/EUVI provides imaging in 171, 195, 284~{\AA} coronal passbands. The flare exhibits a standard two-ribbon structure, along with a ridge at the top of the rising flare arcade \citep{longcope22}. The ridge most prominently shows up in the AIA 193 {\AA} channel with contributions from \ion{Fe}{12} and \ion{Fe}{24}.

\begin{figure*}
    \centering
    \includegraphics[width=0.95\textwidth,trim={0.3cm 4cm 0cm 2cm},clip]{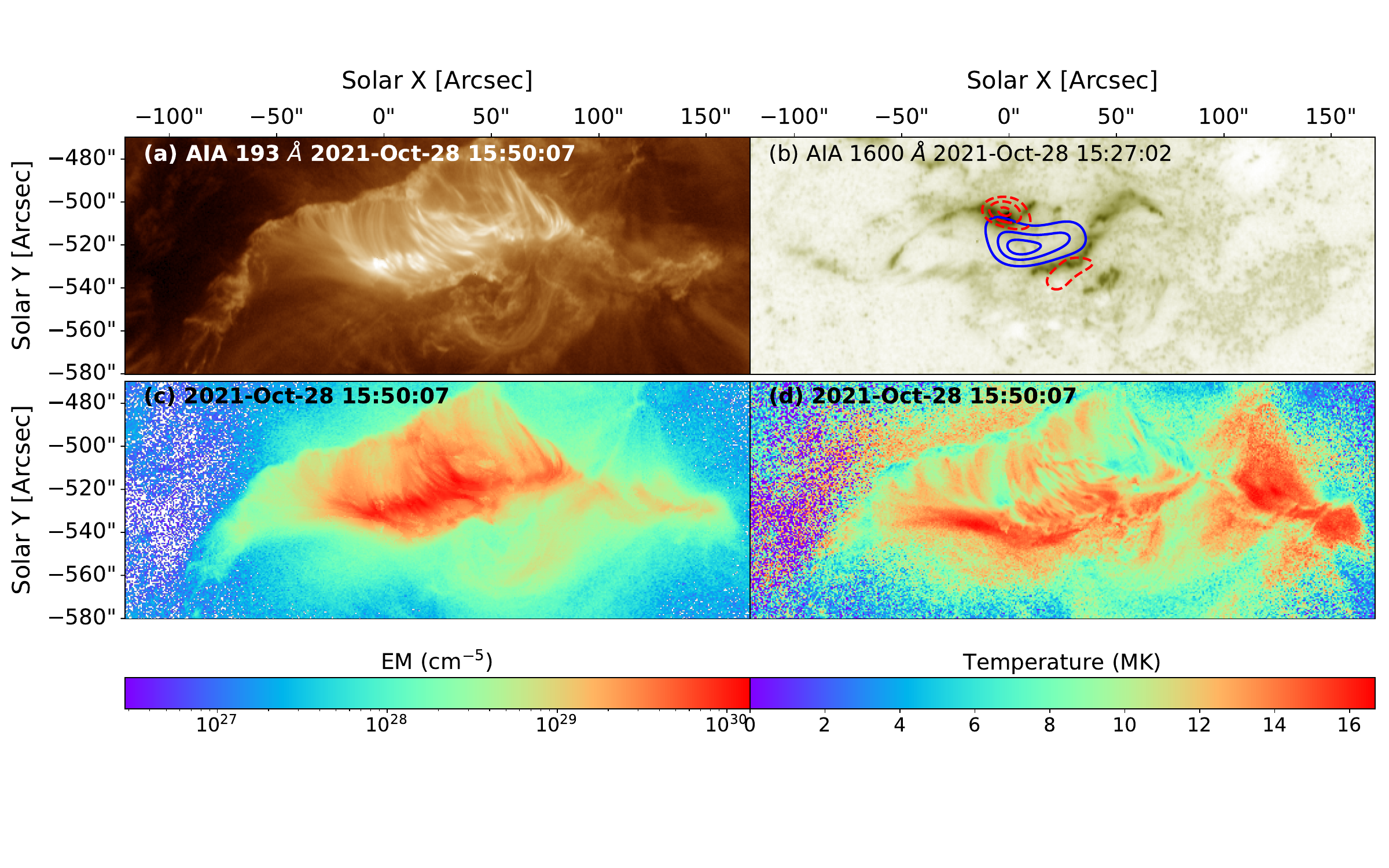}
    \caption{X-class flare observed on October 28, 2021. Panel (a): the post-eruption arcade as observed in AIA 193~{\AA}. Panel (b): Two ribbons of the flare observed in AIA 1600 {\AA}, overplotted with STIX soft X-ray contours of 4{--}15 keV (solid blue lines) and hard X-ray contours of 15{--}25 keV (dashed red lines). Panel (c): the emission measure map of the region integrated over the temperature range of 5$<\log\,T<$7.4. Panel (d): the obtained DEM weighted temperature.}
    \label{fig:flare}
\end{figure*}

\begin{figure*}
    \centering
  \includegraphics[width=0.8\textwidth]{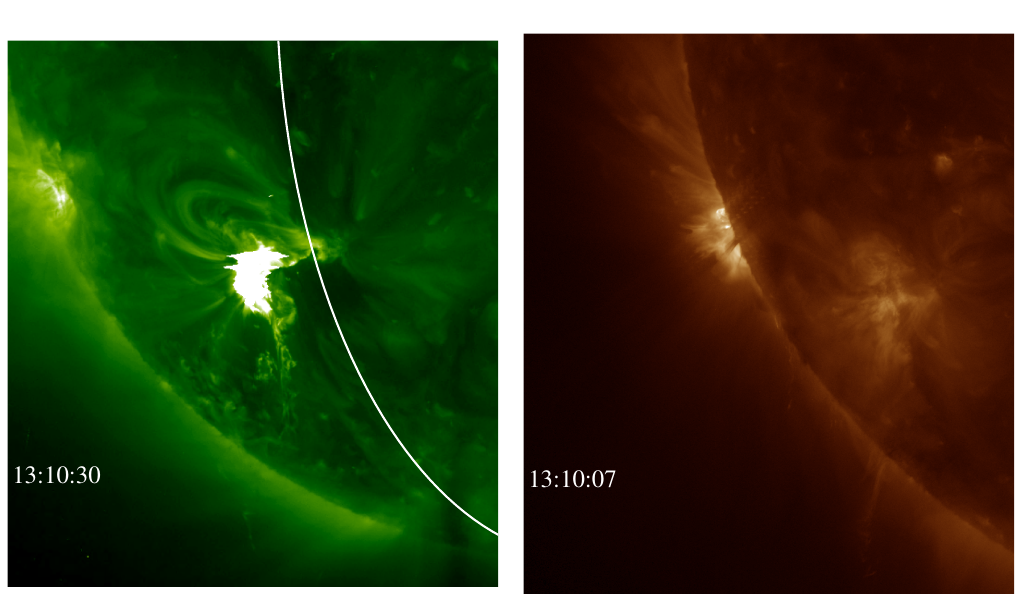}
    \caption{Nearly simultaneous observations of the 2020 November 29 solar flare in EUVI 195 {\AA} (left panel) and AIA 193 {\AA} (right panel), providing complementary views of the event from different vantage points. The displayed EUVI and AIA images correspond to 13:10 UT. The flare is clearly visible in the EUVI image but is not visible from the AIA perspective because it is occulted by the solar limb. This difference in visibility is a consequence of the viewing geometry. The solid white curve in the EUVI image marks the position of the solar limb as observed by AIA, projected onto the EUVI FOV. The animation covers 12:30–15:25 UT on 2020 November 29 and shows the temporal evolution of the flare in both EUVI and AIA viewpoints. The flare becomes visible in the AIA observations only as it emerges above the solar limb. The time stamps in the animated panels indicate the observation times in UT. An animation of this figure is available in the online article.}    
    \label{fig:aia_euvi_perspective}
\end{figure*}

SO/STIX provides X-ray imaging and spectroscopy in the 4-150~keV range. Spectroscopic observations are provided with 32 predefined energy channels distributed in this energy range. STIX is an indirect imager measuring visibilities in the Fourier space, and images can be reconstructed from these visibilities with different algorithms. We use the MEM-GE algorithm \citep{massa20} to construct the STIX intensity maps. GOES/XRS provides sun-as-a-star soft X-ray spectra in two wavelength bands, namely, 0.5{--}4~{\AA} (short channel) and 1{--}8~{\AA} (long channel).

In Fig.~\ref{fig:flare} (top row), we display the flare as observed with AIA~193 {\AA} (panel (a)) and 1600~{\AA} (panel (b), negative colormap, i.e. brighter features appear darker and vice versa). These images reveal the two-ribbon nature of the flare with posteruption arcades \cite[see e.g.,][]{TriBC_2004}. We also overplot the STIX intensity contours (15:27:40 {--} 15:28:00 UT) in 4{--}15 keV (blue solid lines) and 15{--}25 keV (red dashed lines) on an AIA 1600 {\AA} image during the rise phase of the flare (see Fig.~\ref{fig:flare}(b)). The STIX hard X-ray contours align with the AIA 1600 {\AA} ribbons.

\subsection{M Flare on 2020 November 29}\label{sec:m-obs}

The M flare occurred on  2020 November 29 near $\sim [-950\arcsec,-430\arcsec]$ solar coordinates from the AIA perspective. In the AIA images, the footpoints were occulted behind the limb. The flare arcade rises from behind the limb and becomes visible after some time from the AIA perspective. The observation of the flare during the eruption is shown in Fig.~\ref{fig:aia_euvi_perspective}. The left and right panels show the observation of the flare from EUVI 195~{\AA} and AIA 193~{\AA}, respectively. The solid white line on the EUVI 195~{\AA} observation marks the AIA limb from the EUVI perspective. The figure illustrates that the eruption had already happened at $\sim$ 13:10 UT, but the loops are not yet visible from the Earth perspective. The flare was also recorded by STEREO-A/EUVI, and Hinode/XRT. Along with these instruments, there were observations from GOES/XRS and Fermi/GBM. Fermi/GBM provides sun-as-a-star hard X-ray spectra across multiple energy channels, typically covering the range from $\sim$5 keV to $\sim$40 MeV. There were no observations from STIX for this event. For the details of the XRT observations used, please refer to Appendix~\ref{sec:obs_det}.

\begin{figure*}
\centering
    \includegraphics[trim={4.cm 1.cm 8cm 2.cm},clip,width=0.9\textwidth]{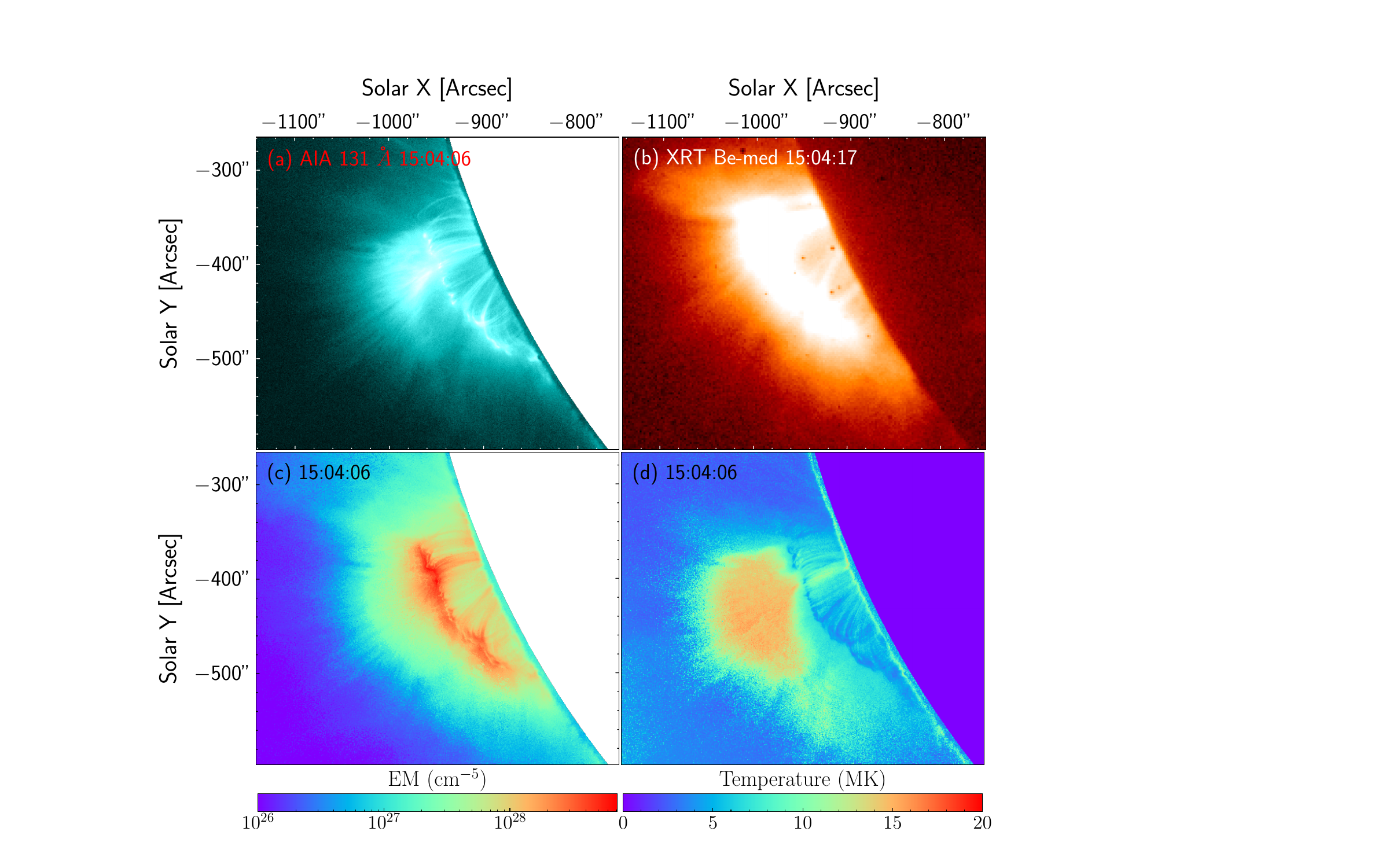}
    \caption{(a) AIA 131 {\AA} observation of the 2020 November 29 flare during its decay phase at 15:04:06 UT. (b) Nearly simultaneous Hinode/XRT Be-med
observation at 15:04:17 UT. (c) EM map derived from the DEM distribution over the temperature range 5 < log T < 7.4. (d) DEM-weighted temperature map of the observed region. The EM and temperature maps correspond to 15:04:06 UT. The animation covers 12:30–15:10 UT on 2020 November 29 and shows the temporal
evolution of the spatial distributions of EM and DEM-weighted temperature throughout the flare evolution. The color bars indicate the EM and temperature values,
respectively. The initial eruption is clearly visible in the temperature maps. The fan is visible in the AIA perspective earlier, as it resides on top of the rising loops,
and rises from behind the loop earlier. The flare loops start becoming visible around $\sim$ 13:10 UT. As the loop keeps rising, we see that the loops have higher EM compared to the fan, while the fan is hotter than the loops. During the evolution of the flare, the southern part of the fan cools down, while the northern part persists. An animation of this figure is available in the online article.}

\label{fig:flare2}
\end{figure*}

The flare exhibits a fan which is visible in the hot channels of AIA (131 and 193 {\AA}) and the XRT channels. Fig. \ref{fig:flare2}a shows an AIA 131 {\AA} image of the flare recorded during the decay phase. In Fig.~\ref{fig:flare2}b, we plot an XRT Be-med filter observation taken nearly simultaneously with the AIA image. For the M class event, the Fermi observations were periodically eclipsed during the duration of the flare. We do not calculate the cumulative nonthermal energy for this event, as the footpoints are occulted behind the limb. Hence, the estimation of cumulative nonthermal energy would not be a fair representation of the total nonthermal energy available.

\subsection{Thermal Energy}\label{sec:therm}

We estimate the thermal energy of the X-class event by calculating the DEM of the flaring region from the six AIA passbands, including 94 {\AA} (\ion{Fe}{10}~$\sim$1.1~MK, \ion{Fe}{18}~$\sim$~7.1~MK), 131 {\AA} (\ion{Fe}{8}~$\sim$~0.4~MK, \ion{Fe}{21}~$\sim$~11~MK), 171 {\AA} (\ion{Fe}{9}~$\sim$0.6~MK), 193 {\AA} (\ion{Fe}{12}~$\sim$~1.6~MK, \ion{Fe}{24}~$\sim$~17~MK), 211 {\AA} (\ion{Fe}{14}~$\sim$~2~MK), 335 {\AA} (\ion{Fe}{16}~$\sim$~2.5~MK) \citep{o'dwyer10,O'Dwyer12}. Near the peak of the flare, several AIA frames are saturated in several instances, and as such, they cannot be used for the analysis. The SUVI temperature response is very similar to AIA~\citep{suvi}. Therefore, whenever necessary, the specific AIA frames can be replaced by those taken by SUVI for thermal energy estimates after coaligning and coregistering the two observations. The AIA observations are coregistered using the functions `update\_pointing' and `register', publicly available in the aiaPy python package. We then take relevant submaps from the AIA observations and align the relevant SUIV observations with AIA observations using the functions `calculate\_match\_template\_shift' and `apply\_shifts' from the publicly available sunkit\_image\footnote{The sunkit\_image package is publicly available at \href{https://docs.sunpy.org/projects/sunkit-image/en/stable/}{https://docs.sunpy.org/projects/sunkit-image/en/stable/}} package. Moreover, we also need to rescale the AIA temperature response functions to account for the binning of the AIA data to match the SUVI resolution. Temperature responses are usually measured in units of $\mathrm{DN.cm^{5}.s^{-1}.pix^{-1}}$. Since we are binning the AIA data to match the SUVI resolution, we multiply the AIA temperature response by the number of pixels binned into one pixel to reflect the binning. Note that since most of the XRT observations during the flare are saturated, we do not include them in our analysis of this flare.

For the M-class event, we estimate the thermal energy using AIA and XRT observations. Here, we bin the AIA observations to XRT pixel size, co-align, and calculate the DEMs. As mentioned in the previos flare, the AIA observations are first co-registerd using `update\_pointing' and `register'. Then the XRT observations are coaligned to AIA 193~{\AA} observations using the functions `calculate\_match\_template\_shift' and `apply\_shifts'. As described earlier, we rescale the AIA temperature response functions to account for the binning of the AIA data.

We use the regularized inversion method \citep{hannah&kontar12} to calculate the DEMs. The observed flux from the individual passbands can be written as
\begin{equation}
    F_{i}~=~\int~DEM_{c}(T)~R_{i}(T)~dT+\delta F_{i}
\end{equation}
where $R_{i}$ is the temperature response of the passband i, $\delta F_{i}$ is the error on the observed intensity for the passband i, and $DEM_{c}(T)$ is the column differential emission measure (in units of $\mathrm{cm^{-5}K^{-1}}$). The DEM inversion was performed for a temperature range $4.5~\le log(T)\le~8$.

With the inverted DEM, we calculate the column emission measure ($EM^{c}~\mathrm{in~units~of~cm^{-5}}$) and DEM-weighted temperature as
\begin{equation}
    EM^{c}~=~\int_{T} DEM_{c}(T)~dT
\end{equation}
\begin{equation}
    \bar{T}~=~\frac{1}{EM^{c}}\int_{T} DEM_{c}(T)~T~dT
\end{equation}

The temperature range of the integration is set to $5 < \log\,T < 7.4$ avoiding the lowest- and highest- temperature bins of the DEM. We calculate and plot the EM (panel (c) in Figs.~\ref{fig:flare} and \ref{fig:flare2}) and the DEM-weighted temperature (panel (d) in Figs.~\ref{fig:flare} and \ref{fig:flare2}) for all the pixels in the field of view (FOV) for both the flares. The column EM is related to the number density via $\mathrm{EM^{c}~=n_{e}^{2}LoS}$ where the LoS is the line of sight through the concerned plasma column.

The main goal of calculating the DEM maps is to estimate the thermal energy (using Eqn.~\ref{eq:t_eneg_1}) arising from various parts of the flare arcade. As alluded to earlier, one of the most crucial quantities is to obtain the volume of the flaring plasma. For our analysis, the volume of the plasma along an individual pixel is given by $V_{j}~=~A\times~LOS_{j}$, where $LOS_{j}$ is the LoS for the jth pixel in the FOV and $A$ is the physical area of a pixel.

We use the above expression for volume along with the emission measure and DEM-weighted temperature estimated from the inverted DEM in Eqn.~\ref{eq:t_eneg_1} and sum over the pixels in the FOV to estimate the thermal energy arising from the FOV. This procedure gives us
\begin{equation}
    U_{Th}~=~\sum_{j}~\frac{3k_{B}A\sqrt{LoS_{j}}}{\sqrt{EM^{c}_{j}}}\int_{T}~DEM_{c}(T)_{j}T~dT
    \label{eq:t_eneg}
\end{equation}
where $EM^{c}_{j}$ and $DEM_{c}(T)_{j}$ are the column EM and the column DEM in 5.0$<$$\log\,T$$<$7.4 for the j-th pixel in the FOV. We have used $n_{e}^{2}\times LoS~=EM^{c}$ and a filling factor $\textit{f}~=~1$. For the 2020 November 29 flare, we mask the solar disk while calculating the DEMs and thermal energy. As evident from Eqn.~\ref{eq:t_eneg}, one of the major uncertainties in determining the emitting volume depends on determining the LoS for individual pixels in the FOV. We manually determine the LoS through the flaring plasma by calculating the height of the flare arcade using observations recorded with AIA and STEREO-A/EUVI from different vantages. We use the height of the arcade to calculate the LoS through the arcade under the assumption that the flare arcade is semicircular with varying height along the length. For further details, please refer to Appendix~\ref{sec:los}.


\subsection{Energy Deposited by the Nonthermal Electrons}\label{sec:non-therm}

\begin{figure*}
    \centering
    \includegraphics[trim={0cm 3cm 1.3cm 3cm}, clip, width=\textwidth]{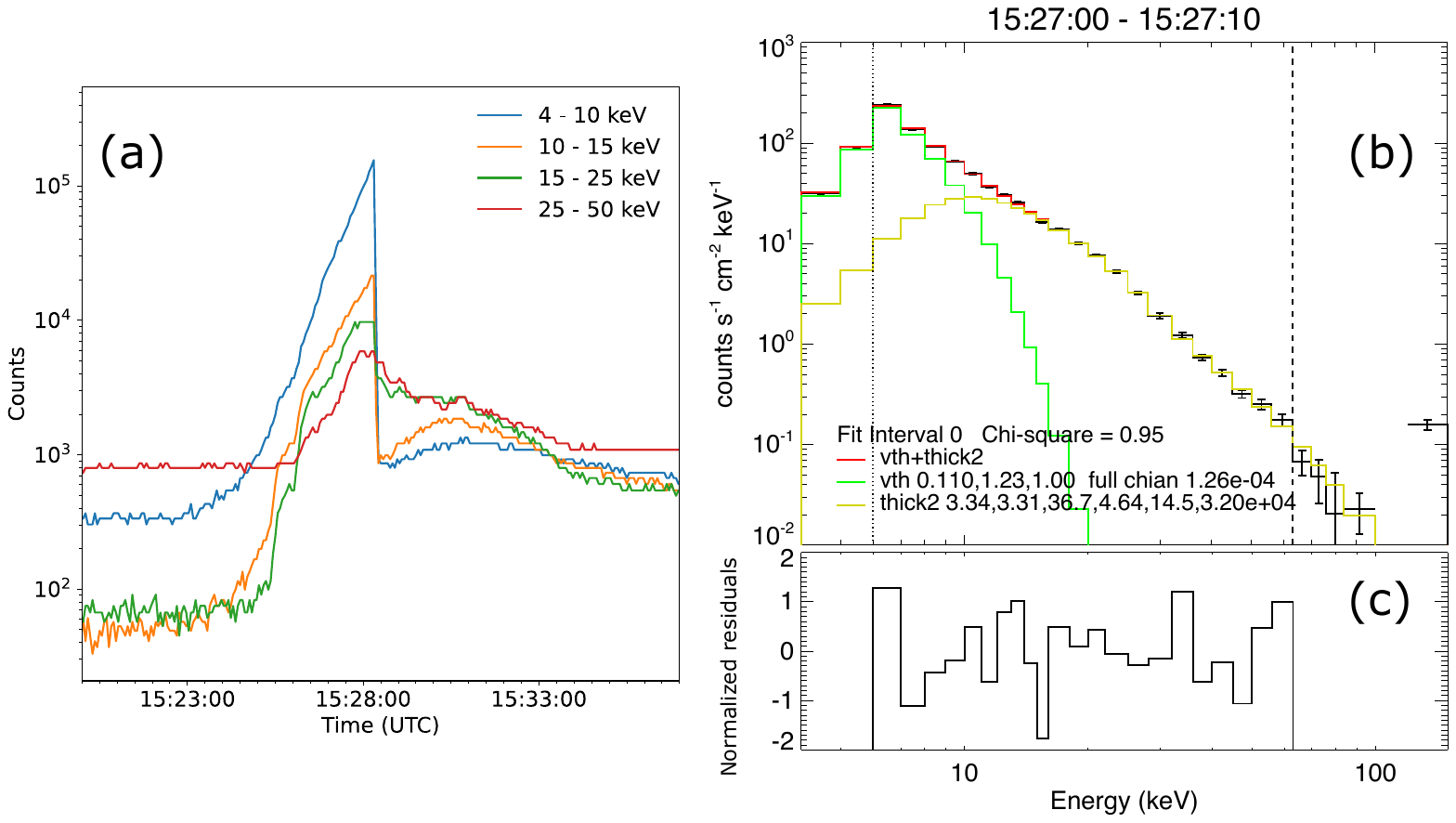}
    \caption{Panel (a): STIX light curve of the 2021 October 28 X-class event in different energy bands as labeled. Panel b: STIX spectra integrated between 15:27:00 and 15:27:10~UT during the impulsive phase, fitted with `thick2' (solid yellow line), `vth' (solid green line) and the complete fit function `vth+thick2' (solid red line). Panel (c) shows the normalized residuals of the fit.}
    \label{fig:stix_an}
    \end{figure*}

We estimate the energy in the nonthermal electrons for the 2021 October 28 X class event by fitting the STIX spectra. In Fig.~\ref{fig:stix_an}(a), we plot the STIX light curve of the event in 4-10 keV (solid blue line), 10-15 keV (solid orange line), 15-25 keV (solid green line) and 25-50 keV (solid red line). The attenuator kicked in around $\sim$ 15:28 UT, which drastically cuts down the intensity to avoid saturation. The attenuator cuts down the X-ray flux by a factor $10^{-8}$ at 6~keV, 2\% at 10~keV and 60\% at 20 keV\citep[for further details refer to;][]{stix}. The hard X-ray peak is visible in the 25-50 keV (solid red line) at $\sim$ 15:28 UT. The soft X-ray peak is visible within the attenuated flux in 4-15 keV (solid blue and orange line) at $\sim$ 15:30 UT.

We closely follow the method described in \cite{emslie12} to estimate the energy deposited by the nonthermal electrons. We fit the STIX spectra of the event averaged over several time bins during the evolution of the flare with `vth' and `thick2' functions available in the `OSPEX' X-ray spectrum fitting package in {\it sswidl}. We show a reference fit to the spectrum obtained over a time bin $\sim$ 15:27:00-15:27:10 UT in Fig.~\ref{fig:stix_an} panel (b) with `vth' (solid green) and `thick2' (solid yellow). The function `vth' is a thermal function. The parameters are the emission measure and temperature of the thermal component and the relative abundances of iron/nickel, calcium, sulfur and silicon with respect to the coronal abundances of CHIANTI \citep{chianti1,chianti}. The `thick2' assumes the nonthermal component to be bremsstrahlung from energetic electrons with an injected spectrum \textbf{$F_{0}(E_{0})~(\mathrm{e^{-}cm^{-2}s^{-1}keV^{-1})}$} in the form of a broken power law:

\begin{equation}
    F_{0}(E_{0})=C_{1}
    \begin{cases}
        0, & E_{0}<E_{min} \\
        E_{0}^{-\delta_{1}}, & E_{min} \le E_{0} < E_{b} \\
        E_{0}^{-\delta_{2}}E_{b}^{\delta_{2}-\delta_{1}}, & E_{b} \le E_{0} < E_{max} \\
        0, & E_{max} \le E_{0}
    \end{cases}
\end{equation}
\label{eq:inj_spec}

The parameters of this model spectrum, e.g., the normalization parameter $C_{1}$, the low- and high-energy cutoffs $E_{min}$ and $E_{max}$, the break energy $E_{b}$ and the power-law indices $\delta_{1}$ and $\delta_{2}$ below and above the break are constrained by the fitting. We fix the relative abundance and high-energy cutoff at $3.2\times 10^{4}$ keV for every fit. The high-energy cutoff is fixed much higher than our concerned energy range ($\sim$~O($10^{1}$ keV)), and we can safely assume that it has a negligible effect on fitting the X-ray spectra \citep{emslie12}. 

The `OSPEX' fitting is done by a forward fitting procedure. The parameters of the functions `vth' and `thick2' are varied to generate a photon spectrum, which is folded through the detector response matrix to produce a count rate spectrum. This count rate spectrum is used to constrain the parameters of the functions through an iterative procedure by minimizing the $\chi^{2}$ between the calculated and measured count rate spectrum. We provide the fitted temperature and the EM of the thermal component in Tab.~\ref{tab1} during various phases of the flare. The EM obtained from the spectra is the volume EM related to the number density via $\mathrm{EM~=n_{e}^{2}}V$, where $V$ is the volume of the concerned plasma. The temperatures listed in Tab.~\ref{tab1} are lower than the upper limit of the temperature range used ($log(T_{max})~=~7.4$ and $log(T_{min})~=~5$) to calculate the EM and DEM-weighted temperature in \S\ref{sec:therm}. We believe this illustrates the consistency of the DEM and X-ray analysis of the thermal properties of the plasma.

\begin{table*}
    \centering
    \resizebox{\textwidth}{!}{%
    \begin{tabular}{|cl||c|c|}
    \hline
         &  & log(T) & EM \\ 
         & \hspace{-1cm}Time (UT) & of thermal component & ($cm^{-3}$) \\
    \hline
        Impulsive phase & \hspace{1cm}15:26 & 7.098 & $10^{48}$\\
        HXR peak & $\sim$ 15:27:20 - 15:28:20 & 7.19 & $3\times 10^{48}$\\
        Right after SXR peak & $\sim$ 15:35:39 - 15:36:34 & 6.88 & $4.1\times 10^{49}$\\
        Into the decay phase & \hspace{0.9cm}14:48:20 & 6.5 & $2\times 10^{49}$\\
        \hline
    \end{tabular}}
    \caption{Fitted temperature of the hotter component of the thermal plasma during various stages of the 2021 October 28 flare.}
    \label{tab1}
\end{table*}

The nonthermal energy deposited by the electrons ($\Delta~U_{e}$) at an interval $t=[t^{\prime}, t^{\prime}+\Delta t]$ can be estimated by integrating the best-fit electron energy spectrum via

\begin{align}
\Delta~U_{e}(t=t')~&=~A~\Delta t\int_{E_{min}}^{E_{max}}~E_{0}~F_{0}(E_{0})(t=t^{\prime})~dE_{0}\notag \\
&=~\Delta t\int_{E_{min}}^{E_{max}}~E_{0}~\dot{N}(E_{0})(t=t^{\prime})dE_{0}
\end{align}
where $\dot{N}(E_{0})$ is the injected electron rate spectrum $(\mathrm{e^{-}s^{-1}keV^{-1}})$ and the electron energy distribution is constrained by fitting the count spectra for the time interval $[t^{\prime}, t^{\prime}+\Delta t]$ (please refer to Appendix~\ref{sec:elec_eneg}). The nonthermal component was fitted using the OSPEX thick-target model (\texttt{thick2}). Although Eqn.~(6) is expressed in terms of the injected electron spectrum, $F_0(E_0)$, the fitted normalization parameter corresponds to the total electron injection rate above the low-energy cutoff, $\dot{N}_0$ (electrons~s$^{-1}$). This normalization was therefore used to calculate the nonthermal electron energy. The cumulative energy deposited into the footpoint over time by the nonthermal electrons is a good indicator for the source of the thermal energy of the plasma. We add the energy deposited at the footpoints by the nonthermal electrons from every time bin, to estimate the cumulative energy deposited by the nonthermal electrons up until that instant: $$U^{cumulative}_{e}(t)~=~\sum_{t'=t_{0}}^{t}~\Delta~U_{e}(t')$$
\section{Results}\label{res}

\begin{figure}
    \centering
    \includegraphics[trim={0cm 1cm 0cm 0cm}, clip, width=0.5\textwidth]{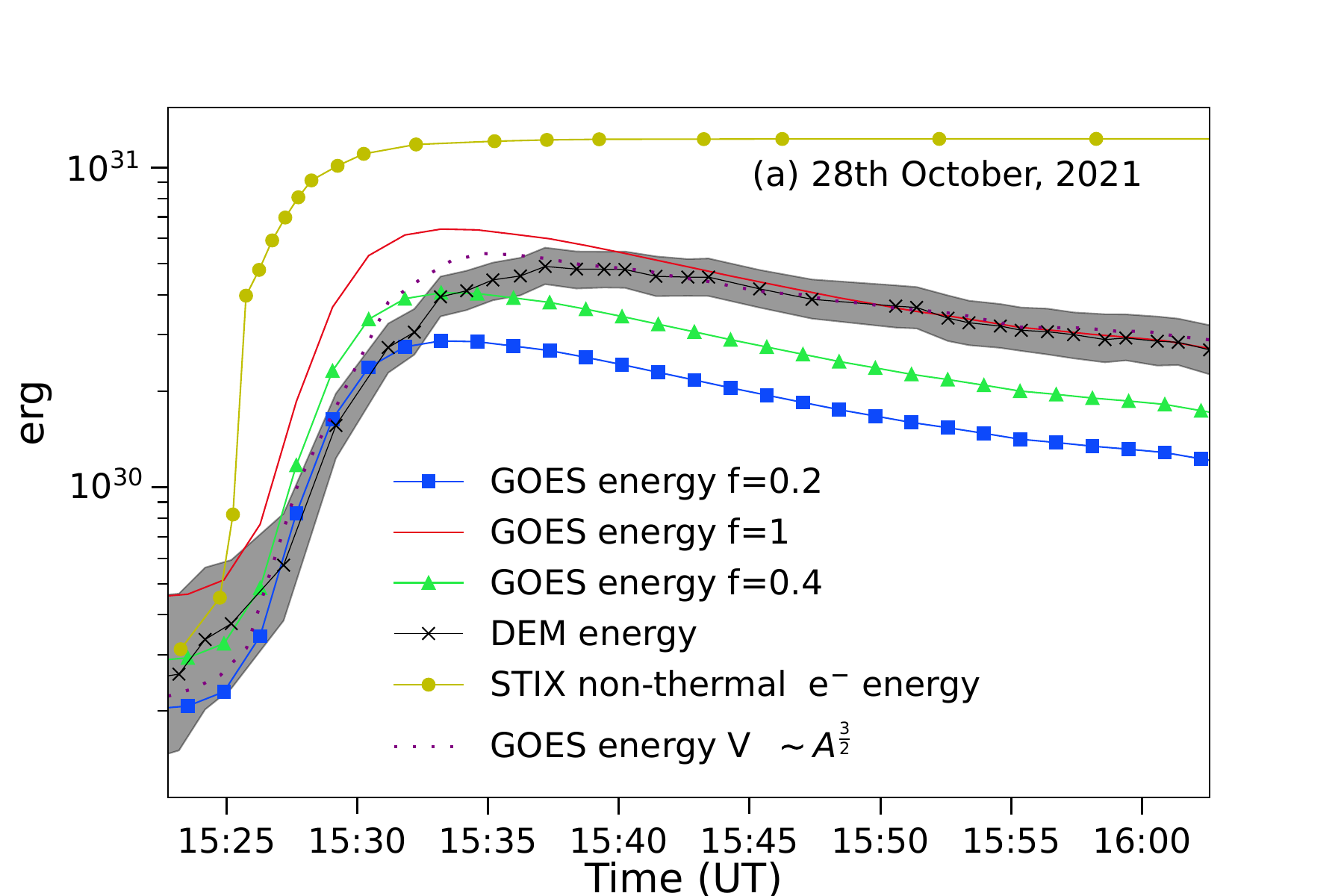} \\
    \includegraphics[trim={0cm 0cm 0cm 1.2cm}, clip, width=0.5\textwidth]{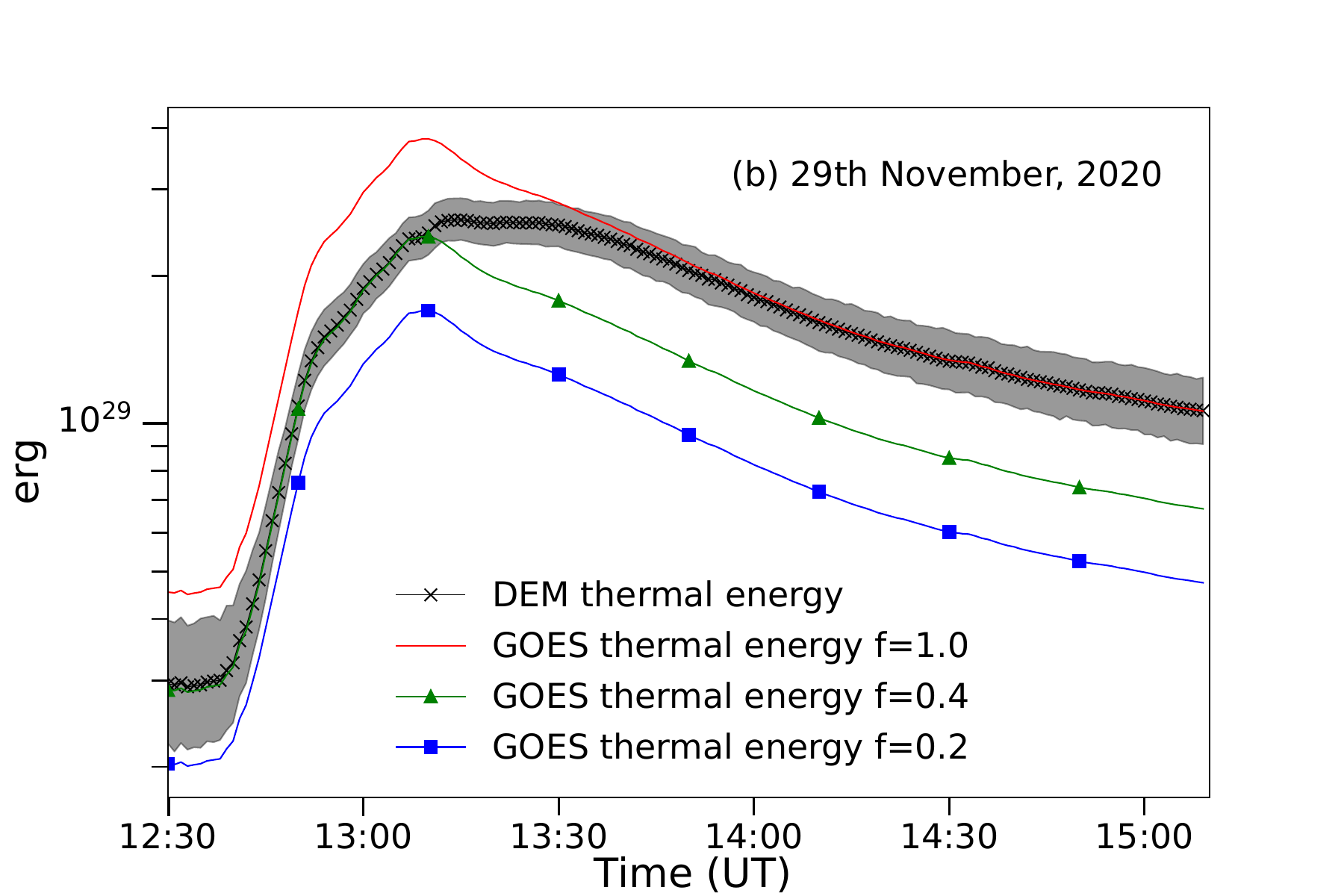}
    \caption{(a) Temporal evolution of thermal energy for the 2021 October 28 flare as measured using the GOES light curve using the effective volume and a filling factor \textit{f}~=~1 (solid red), \textit{f}~=~0.4 (green triangles), \textit{f}~=~0.2 (blue squares). The purple dotted line shows the thermal energy calculated from the GOES light curve but the volume inferred from the area of the flaring arcade with STIX SXR images, under the assumption that $V\sim A^{\frac{3}{2}}$ and black crosses show the thermal energy calculated from the DEMs obtained. The shaded black region shows the propagated uncertainty in the thermal energy. We also plot the evolution of cumulative nonthermal energy as estimated from STIX (lime green circles). (b) Temporal evolution of thermal energy for the 2020 November 29 flare as measured from GOES light curves with a constant effective volume and filling factor \textit{f}~=~1 (solid red), \textit{f}~=~0.4 (green triangles), and \textit{f}~=~0.2 (blue squares) and that calculated from the DEMs inferred from the imaging and a varying volume from the imaging (black crosses). The black shaded region shows the propagated uncertainty in the thermal energy.}
    \label{fig:eneg}
\end{figure}

\begin{figure}
    \centering
    \includegraphics[trim={1.5cm 0cm 0.5cm 0cm},clip,width=0.52\textwidth]{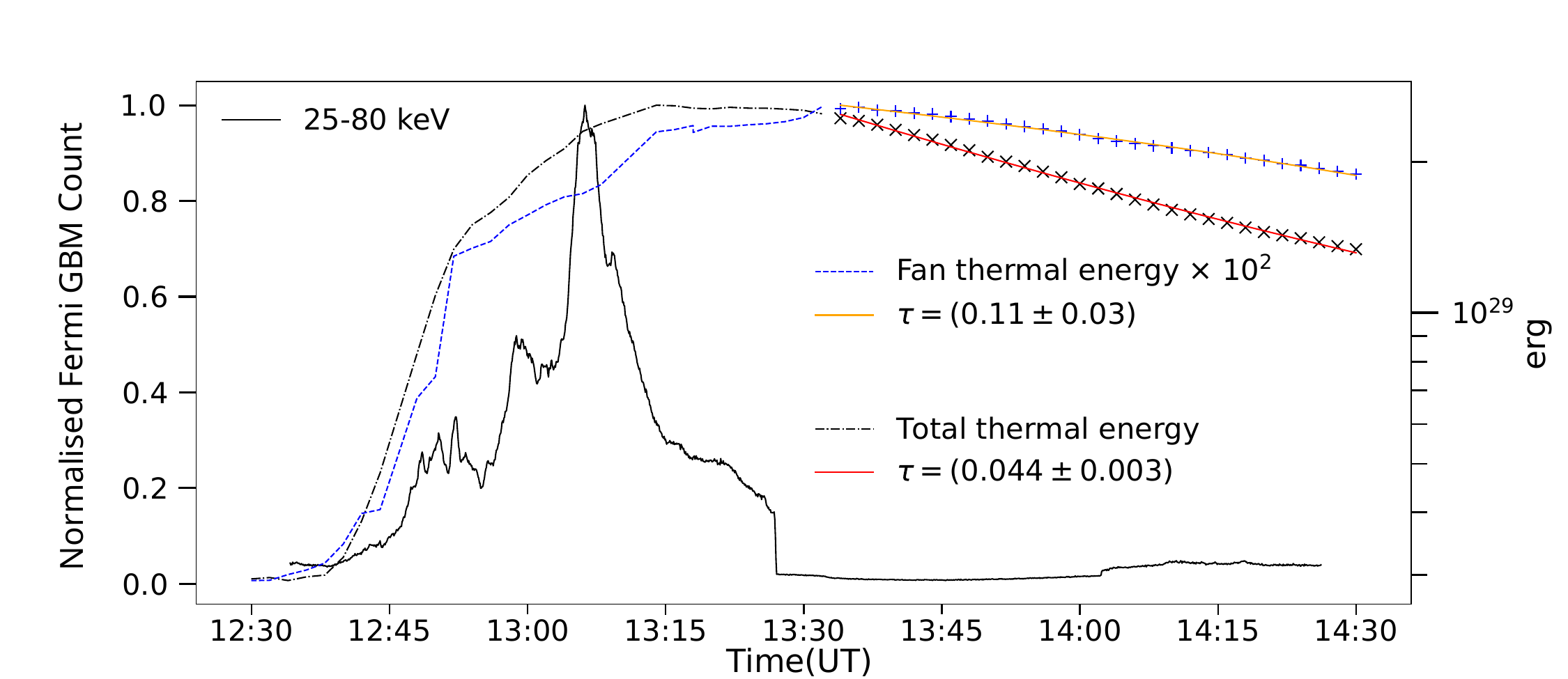}
    \caption{Calculated thermal energy for the 2020 November 29 flare. The total thermal energy of the flare (black dotted-dashed) in comparison to the thermal energy from the fan multiplied by $10^{2}$(blue dashed) and the normalised Fermi 25{--}80~keV hard X-ray count (black solid). The orange and the red solid lines show the fit to the thermal energy output of the fan and the total thermal energy output.}
    \label{fig:fan_eneg}
    \end{figure}

We plot the estimated thermal and nonthermal energy as a function of time in Fig.~\ref{fig:eneg}(a). The black solid curve with crosses and red solid curve shows the evolution of thermal energy estimated using DEM and temperature from AIA and GOES light curves, respectively. The shaded black region shows the uncertainty in the thermal energy calculated using the inverted DEMs. This quantity is calculated by propagating the uncertainties in the DEMs through Eqn.~\ref{eq:t_eneg}. In addition, a key component of Eqn.~\ref{eq:t_eneg} is the inferred LoS calculated with the process described in Appendix \ref{sec:los}. We have the uncertainty in the calculated heights for the traced loop top. These uncertainties are then propagated under a semicircular loop assumption to calculate the uncertainties in the LoS from individual pixels. We then add the uncertainties arising from the DEM estimates and the LoS in quadrature to arrive at the net uncertainty in the thermal energy. We find that the contributions from the uncertainties in the LoS component is the major contributor to the total uncertainty of the thermal energy. It is worth mentioning that the LoS calculated this way might be an overestimation. The LoS through the flaring region might be passing through a single or a collection of loops. We are assigning the entire length to the LoS even though the emission measure along that entire length might be highly localized. This ensures that the LoS estimated from this method will always be an overestimate. Note that, since GOES does not provide any spatial information, in order to obtain the effective volume, we first estimate the loop length using RTV scaling \citep{rtv78,serio91}. We take the GOES observations and assume the flare to be a single RTV loop event. From the GOES observation, temperature and EM are calculated to construct the phase diagram to identify the evaporation and radiative cooling phase of the flare. By demanding that the cooling loop remains in equilibrium, i.e., the conductive and radiative cooling timescales are similar, we obtain an estimate of the length. For further details, please see \cite{reeves_energy_2026}. Note that since the RTV scaling implicitly assumes that the flare arcade is in mechanical equilibrium, the effective volume estimated using this method will only be applicable during the decay phase of the flare. Since the assumption that the filling factor is 1 may also be susceptible to uncertainties, we also compute and plot the thermal energy evolution curve using \textit{f}~=~0.4 (green solid line with triangles) and \textit{f}~=~0.2 (blue solid line with squares). We also over plot the thermal energy that is computed using the EM and temperature obtained from GOES but the volume inferred from STIX soft X-ray contours, under the assumption that $V\sim A^{\frac{3}{2}}$ (purple dotted line). This estimate of the volume is independent of the RTV scaling law and incorporates the observed temporal evolution of the flaring source size through the STIX soft X-ray contours, thereby relaxing the assumption of a fixed source volume throughout the flare.

The interesting trend in Fig.~\ref{fig:eneg}(a) is that the thermal energy calculated from the constrained DEMs (solid black curve with crosses) is closer to a volume filling factor \textit{f}~=~0.2 (solid blue curve with squares) in the impulsive phase but is asymptotic with a filling factor \textit{f}~=~1 (solid red curve) during the decay phase. This result indicates that the flare loops during the impulsive phase do not fill up apparent volumes similar to those in the decay phase. The change in the effective filling factor is indicative of the sharp change in the volume during the impulsive phase through to the decay phase.

The lime green solid line with circles in Fig.~\ref{fig:eneg}(a) shows the cumulative energy in the nonthermal electrons. This quantity is the amount of energy deposited at the flare footpoints, and one of the sources of the thermal energy of the flare. The cumulative nonthermal energy of electrons $\simeq~1.6\times 10^{31}$ erg is greater than the peak thermal energy calculated from the DEM estimates $\simeq~0.49^{+0.07}_{-0.06}\times 10^{31}$ erg, illustrating that the nonthermal component of the flare injected enough energy into the solar atmosphere to power the thermal component.

For the 2020 November 29 event, the STEREO-A perspective looks down into the supra-arcade plasma sheet. Thus, the LoS of this feature cannot be calculated as demonstrated in Appendix~\ref{sec:los} for the supra-arcade pixels. For the supra-arcade fan pixels in the FOV, we assume an LoS $\simeq~8~\textrm{Mm}$, as suggested in several other studies \citep[see e.g.,][]{savage10,seaton17,li18}. We use the series of calculated LoS maps, along with Equation~(\ref{eq:t_eneg}), to estimate the thermal energy as a function of time and plot it in Fig.~\ref{fig:eneg}(b). The black solid curve with crosses shows the thermal energy calculated from the DEMs. The red solid curve shows the thermal energy calculated from the GOES light curves and the constant effective volume calculated assuming an RTV loop with a volume filling factor \textit{f}~=~1. The thermal energy estimated from the GOES observation, using the effective volume obtained from the RTV approximation, is clearly an overestimate in the impulsive phase. But, similar to the previous scenario, it is a good estimator of the thermal energy in the decay phase. Similar to Fig.~\ref{fig:eneg}(a), the solid green curve with triangles and solid blue curve with squares show the thermal energy estimates from the GOES observation with a volume filling factor \textit{f}~=~0.4~and~0.2,~respectively. It is worth mentioning here that the inital part of this flare was occulted behind the limb. This would imply that various estimates of the thermal energy are most likely underestimates. Even in that scenario, the similar effects of the volume estimation are clearly visible in this case as we see the thermal energy estimates match in the decay phase.

There have been several studies that suggest that the plasma in the fan is directly heated \citep{hanneman14,chen17,reeves17,warren18,cai22,xie23}. Unlike the flare arcade, the thermal output of the fan is not directly related to the energy deposited by the nonthermal electrons and ions at the footpoint. Hence, this different mechanism should also be reflected in the time evolution of the thermal output of the fan, compared to the thermal output of the loops. Under the assumption of the LoS~$\mathrm{\sim 8~Mm}$ in the fan region, we separately calculate the contribution from the fan to the total thermal energy for the 2020 November 29 event.

Fig.~\ref{fig:fan_eneg} shows the thermal energy of the fan as a function of time (blue dashed line) in comparison to the total thermal energy of the 2020 November 29 event (black dotted-dashed line). The normalized Fermi GBM 25 {--} 80 keV count rate (black solid line) peaks slightly earlier than the total thermal energy of the event. The thermal energy from the fan is $\sim$ 2 orders of magnitude lower than the total thermal energy of the event. The thermal energy of the fan also peaks later ($\sim$ 20 minutes) compared to the total thermal energy. After the thermal energy of the fan peaks, the thermal energy of the fan (blue plus signs) and the total thermal energy of the event (black crosses) are fitted with a decay of the form $Ae^{-\frac{t}{\tau}}$ as a function of time. The fits are shown with orange and red solid lines for the fan and the total thermal energy, respectively. The values of the $\tau$ are ($0.11~\pm~0.03$) days and ($0.044~\pm~0.003$) days, respectively, for the fan and the total thermal output. The plots show that the thermal energy of the fan decays more slowly compared to the total thermal output.

\section{Summary and Discussion}\label{sec:dis}

We have used AIA, SUVI, and XRT observations to calculate DEM maps and estimate the thermal energy for two solar flares as a function of time. In addition, we have also used observations from AIA and STEREO-A to calculate the geometry of the flare loops and estimate the LoS for the AIA observations. To constrain the nonthermal energy in the 2021 October 28 event, we have used STIX observations.  
 
Our findings suggest that a single value of the volume filling factor is inadequate to describe the evolution of thermal energy throughout the duration of the flare. As such, we need to estimate the volume of the flaring plasma as a function of time. In Fig.~\ref{fig:eneg}(a), the thermal energy calculated from {\it GOES} with various filling factors demonstrates this concept perfectly. During the impulsive phase, the thermal energy calculated from the DEMs is consistent with \textit{f}=0.2, and later in the decay phase, it is consistent with \textit{f}=1. This result demonstrates how the volume of the flare arcade is changing over time with respect to the volume in the decay phase. One possible interpretation is that energy release and particle acceleration initially occur in localized reconnection regions and individual magnetic strands, resulting in a relatively small effective filling factor during the impulsive phase. As chromospheric evaporation proceeds and additional strands become filled with hot plasma, a larger fraction of the flare arcade contributes to the observed emission, leading to an increase in the effective filling factor toward the decay phase. However, the filling factor is not directly measured in this work, and other effects, such as unresolved fine structure or limitations in the volume estimation, may also contribute to the observed evolution. The thermal energy calculated from the $V\sim A^{\frac{3}{2}}$ assumption agrees well with the thermal energy calculated from constrained DEMs in the decay phase. But it still predicts higher energy in the impulsive phase. This discrepancy signifies that the assumption of flare area scaled expansion, i.e. inferring the flaring plasma volume by scaling the imaged flaring area (e.g., $V\sim A^{\frac{3}{2}}$) may not be valid at the initial rise in the impulsive phase for some flares. Our results are in line with the findings of \cite{hilarie05} (For details, please refer to Table~5 therein and the corresponding discussion).

Our results also demonstrate the utility of estimating the volume from different vantage points as a function of time. For events like the X-class event on 2021 October 28, the on-disk imaging allows the estimation of the volume from the flare ribbon area under the assumption of flare area scaled expansion. But for scenarios like the limb event on 2020 November 29, where the flare ribbons are not visible from any imaging observation, or the visible footpoint and/or visible portions of the loop are projected at a very high angle, estimating the volume of the loop by calculating the height of the loop at various points serves as an important tool in estimating the thermal energy at various phases of the flare. 

These results demonstrate that the accurate determination of volume can have significant implications for thermal energy estimates as well as partition between thermal and nonthermal energies.  While the former relates to the total energetics of the flares, the latter relates to the efficiency of converting the energy deposited by nonthermal electrons into the thermal energy of the ambient plasma. For both the flares analyzed here, our results demonstrate that the evolving volume over the evolution of the flare affects the thermal energy estimates significantly, especially during the impulsive phase. A constant volume assumption can overestimate the thermal energy in the impulsive phase. Similarly, while the assumption $V~\sim~A^{\frac{3}{2}}$ gives a better estimate than assuming a constant volume, it still can overestimate the thermal energy in the impulsive phase. This overestimation can lead to an overestimation of the efficiency of converting the nonthermal energy into thermal energy.

For the 2020 November 20 flare, we have also estimated the thermal energy for the fan and compared the evolution of the thermal energy of the fan with respect to the total thermal energy of the event. 
In Fig.~\ref{fig:fan_eneg}, the thermal energy from the fan (blue dashed line) is $\sim$ 2 orders of magnitude lower than the total thermal energy of the event (black doted-dashed line). The thermal energy also peaks much later ($\sim$ 20 minutes) compared to the total thermal energy. This result shows that the fan plasma is being heated directly by a process different from the flare arcade (e.g., SADs \citep{reeves17}, plasma flow turbulence \citep{xie23}). The fan also cools slower than the arcade, which indicates that either continuous heating is present in the fan during the decay phase of the flare or there is suppression of cooling \citep[e.g.,][]{xie23}. The event had both footpoints occulted from the Earth's perspective, so it is a fair assumption that most of the hard X-ray is from the loop-top coronal source. This circumstance explains the near-simultaneous peak in the Fermi hard X-ray (black solid line) and the thermal energy peak from the flare.

Our results exhibit the importance of different solar missions that can observe the Sun with higher spatial resolution (to resolve the finer structures better) and from various vantages (to triangulate the geometry). The ability to spatially resolve the temperature structure of the flaring plasma not only gives us a better estimation of the thermal energy, but it also allows us to spatially separate various portions of the flaring plasma (e.g., for the 2020 November 29 event, we could separate the contribution of the fan from the total thermal energy). This separation enables us to demonstrate that a different heating mechanism was at play in the fan. However, we do note that the reliability of any such estimations needs to be rigorously tested with observations of various flares from various geometric projections.

\section*{Acknowledgements}
    SR, KKR, and CSM acknowledge the supported by the NASA HSO-Connect program, grant number 80NSSC20K1283. KR also received support from NSF grant number AGS-2334929. SM is supported  by the ESA Research Fellowship program. DT acknowledges support from ISRO/RESPOND for the project “Solar Flares: Physics and Forecasting for Better Understanding of Space Weather”, ISRO/RES/2/438/22-23. S.M acknowledges support from the European Space Agency Fellowship program, the Parker Solar Probe mission as part of NASA’s Living with a Star (LWS) program under contract NNN06AA01C, and from the NASA grant 80NSSC25K7028. SR is supported by ANRF NPDF Grant No. PDF/2025/005797. The AIA data used here are courtesy of {\it SDO} (NASA) and the AIA consortium. {\it Hinode} is a Japanese mission developed and launched by ISAS/JAXA, with NAOJ as domestic partner and NASA and STFC (UK) as international partners. It is operated by these agencies in cooperation with ESA and the NSC (Norway). Solar Orbiter is a space mission of international collaboration between ESA and NASA, operated by ESA. The STIX instrument is an international collaboration between Switzerland, Poland, France, Czech Republic, Germany, Austria, Ireland, and Italy. This research used JHelioviewer \citep{jvwr}, version 4.1.5 \citep{sunpy_ver} of the SunPy open-source software package \citep{sunpy20} and PYTHON packages NumPy \citep{numpy}, Matplotlib \citep{matpltolib}, SciPy \citep{scipy}, aiaPy\citep{aiapy}, \href{https://docs.sunpy.org/projects/sunkit-image/en/latest/}{sunkit\_image}. CHIANTI is a collaborative project involving George Mason University, the University of Michigan (USA), University of Cambridge (UK) and NASA Goddard Space Flight Center (USA).

\facilities{SDO (AIA), STEREO (EUVI), GOES(XRS, SUVI), SolO (STIX)}

\appendix
\renewcommand\thefigure{\thesection\arabic{figure}}
\setcounter{figure}{0}

\section{Line of Sight (LoS) Determination}\label{sec:los}

We use cotemporal STEREO-A 171 {\AA}, 195 {\AA}, and AIA~171 {\AA}, 193 {\AA} images with \textit{scc\_measure.pro}, available in the \textit{sswidl}, to calculate the height of the loop. This routine allows us to select a point on the observation from one of the two vantages. The line of sight (LoS) through the same point is shown on the observation from the different vantage. The same point can be identified on the projected LoS by the user by identifying similar emission characteristics. The program determines the 3D coordinates of the point (heliographic latitude,longitude, and radial distance). We carry out the same measurement at various positions along the loop top to calculate the change in loop height across the arcade. With the different height measurements at various locations, we can calculate the volume of the flaring plasma under a semicircular assumption. We note that the height estimation using \textit{scc\_measure.pro} is limited by our identification of ``similar emission characteristics" between the two observations from AIA and STEREO-A. We choose multiple points on the top of the arcade and calculate the height of the arcade at various locations tracing the loop top. The number of points we consider is not fixed and varies from frame to frame. After this, using the chosen points, we use interpolation to spatially trace the loop top from the AIA perspective, and the calculated height at these points gives us how the height of the loop top changes across the arcade. We assume a semicircular loop geometry with the height of the loop top to calculate the LoS along every pixel within the flare arcade. It is worth reiterating that a majority of the uncertainty in determining the LoS would be arising from the identification of the loop top in two different vantages.

\begin{figure*}
    \centering
    \includegraphics[width=\textwidth, trim={1cm 5cm 1cm 8cm}, clip]{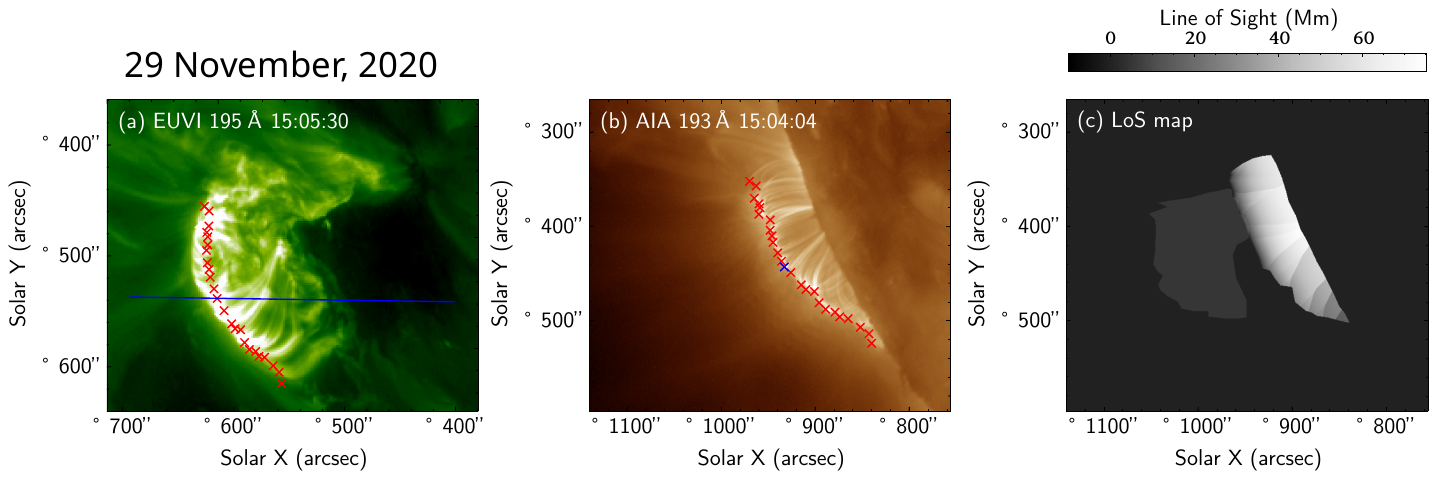}
    \caption{(a) STEREO-A/EUVI 195 {\AA} observation of the November 29 flare in the decay phase. The blue solid line is the LoS from the AIA perspective in panel (b) projected onto the STEREO-A perspective. The red crosses mark the other red crosses from AIA perspective marked on the loop top visible from the STEREO-A perspective. (b) SDO/AIA 193 {\AA} observation around same time. The red and blue crosses marks various points on the top of the arcade used to trace the loop top. The LoS goes into the page from AIA perspective. The LoS of the region is shown in panel (c). The LoS is {\bf longer} near the base of the loops and shorter near the loop top. The fan is assumed to be constant LoS.}

    \label{fig:flare_orient2}
\end{figure*}

 We show the STEREO-A/EUVI 195~{\AA} and AIA 193~{\AA} observation for the 2020 November 29 flare in Fig.~\ref{fig:flare_orient2} panel (a) and (b) respectively. The blue cross marked in Fig.~\ref{fig:flare_orient2}.(b) is the LoS going into the page from AIA perspective at that position of the loop top. The blue line marked in Fig.~\ref{fig:flare_orient2}(a) is the same LoS projected onto the STEREO-A perspective. The red crosses marked on the AIA 193~{\AA} loops mark the points considered to infer the loop top from the AIA perspective. The LoSs in all of these points similarly go into the page in the AIA perspective (panel (b)). The red crosses marked on the Fig.~\ref{fig:flare_orient2}(a) EUVI 195~{\AA} observations mark the positions of the same points in the EUVI perspective. In Fig.~\ref{fig:flare_orient2}(c) we show the inferred LoS map for these two frames. The fan is assumed to have a constant LoS depth, as mentioned earlier. For the loops, we calculate the LoS assuming a semicircular loop geometry with the height inferred from \textit{scc\_measure.pro}. The inferred LoS is shorter near the loop top and increases as we move closer the the footpoints, exhibiting the variable LoS across the observation frame.

\begin{figure*}
    \centering
    \includegraphics[width=\textwidth, trim={0.5cm 7cm 1cm 8cm}, clip]{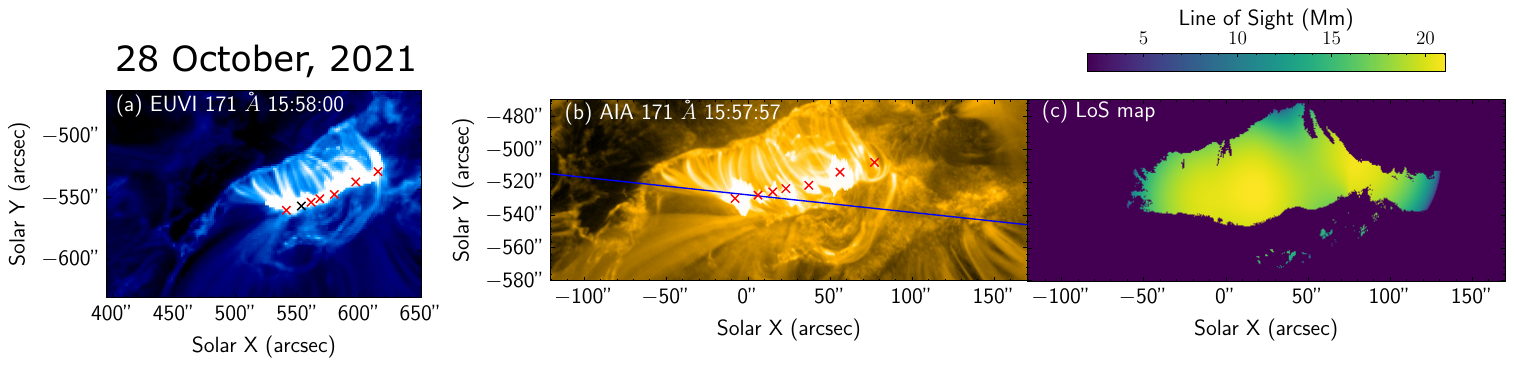}
    \caption{(a) STEREO-A/EUVI 171 {\AA} observation of the October 28 flare arcade in the decay phase. The red and black crosses mark several points on the top of the arcade. The LoS goes into the page through these points. (b) SDO/AIA 171 {\AA} observation of the flare arcade. The blue line marks the LoS through the arcade via the black cross from the STEREO-A perspective projected to the AIA perspective. The red crosses mark the other red crosses from the STEREO-A perspective marked on the loop top visible from the AIA perspective. The line of sight of the region is shown in panel (c).}
    \label{fig:flare_orient}
\end{figure*}

We display STEREO-A/EUVI and AIA 171~{\AA} images taken nearly simultaneously in Fig.~\ref{fig:flare_orient} (a)~and~(b), respectively for the 2021 October 28 event. The red and black crosses in Fig.~\ref{fig:flare_orient}(a) show a point at the top of the flare arcade. The LoS goes into the page through that point from the STEREO-A vantage. The blue line in Fig.~\ref{fig:flare_orient}(b) shows the LoS through the point in Fig.~\ref{fig:flare_orient}(a) projected to SDO/AIA point of view. This demonstrates the geometric effect of observing from different vantage points. In Fig.~\ref{fig:flare_orient}(c) we show the inferred LoS map from the AIA perspective. 

The extent of the flare arcade is calculated by selecting pixels from the FOV that are located within an EM contour of 5\% of the peak EM value for the 2021 October 28 event. It is possible to calculate the extent of the flare arcade from the intensity observed from any of the SDO/AIA or STIX imaging (for further details about the STIX imaging procedure, please refer to \cite{massa20}). However, due to the highly multithermal nature of the plasma, this procedure might be prone to missing significant portions of the flare arcade. The EM inferred from the DEM, on the other hand, reflects the density of the plasma in the entirety of the concerned temperature range of $5<\log\,(T)<7.4$. Therefore, we find that a 5\% contour of peak EM gives a better estimate of the extent of the flare arcade. Outside of the flare arcade, we assume a LoS~$\sim$~2 Mm (the average thickness of the chromosphere). For the 2020 November 29 event, it is easier to define the extent of the flare arcade, as it is observed on the limb from the Earth perspective. We isolate the flare arcade by taking an intensity cut in the AIA 171~{\AA} observations, after masking the solar disk. The fan is isolated by taking a cut in the temperature maps obtained from the DEM analysis. The LoS for the fan is assumed to be 8~Mm, as mentioned earlier.

\renewcommand\thefigure{\thesection\arabic{figure}}
\setcounter{figure}{0}
\section{Details of the Imaging Observations Used}\label{sec:obs_det}

\begin{figure}
    \includegraphics[trim={0.cm 0.5cm 0.7cm 0cm}, clip, width=0.9\linewidth]{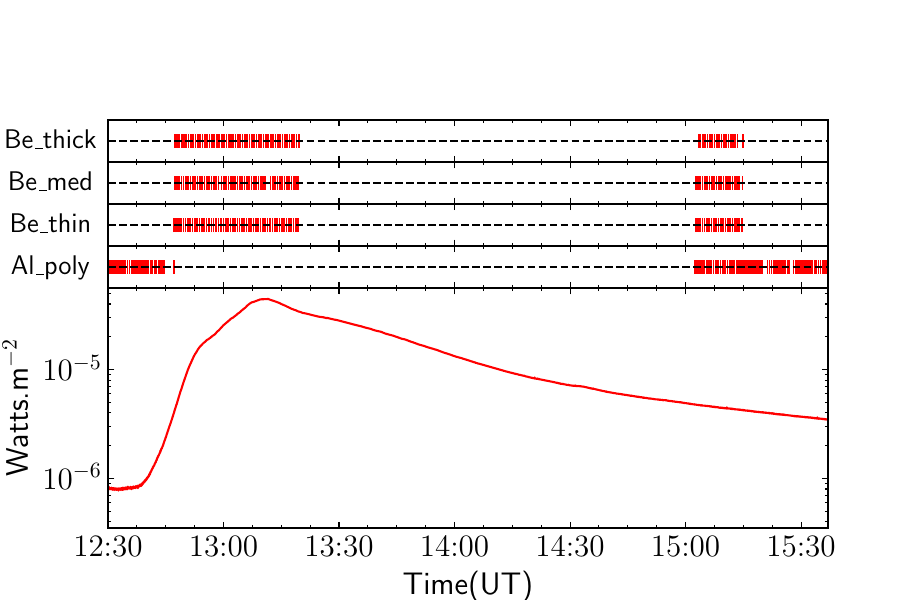}
    \caption{Details of various XRT 
    filters used for the 2020 November 29 flare.}
    \label{fig:det_obs}
\end{figure}

In this work, we have used observations from various imaging EUV and SXR observations, e.g. SDO/AIA, GOES/SUVI, and Hinode/XRT spanning various filters, for the purpose of calculating the DEMs. The Hinode/XRT observations were used for the 2020 November 29 flare only. In this section, we briefly highlight which XRT filters were used at what time during the flare. In Fig.~\ref{fig:det_obs} we show the timing of various filters observation in comparison to the GOES light curve. During a large chunk of the decay phase of the flare, the XRT RoI observations were pointed at an active region at the disk center, while the full disk observations of Al\_poly were heavily saturated. Hence, the large gap is seen in the Al\_poly observations and all other observations in Fig.~\ref{fig:det_obs}.

\renewcommand\thefigure{\thesection\arabic{figure}}
\setcounter{figure}{0}
\section{Calculating Injected Nonthermal Energy from the Constrained Electron Energy Distribution}\label{sec:elec_eneg_2}

The spatially integrated HXR spectrum at Earth is given by 

\begin{equation}
I(\epsilon)~=~\frac{1}{4\pi R^{2}}\int_{\epsilon}^{\infty}Q(\epsilon,E)~\bar{F}(E)~dE
\end{equation}
 where $\epsilon$ is the photon energy, $E$ is the electron kinetic energy, $Q(\epsilon,E)$ is the bremsstrahlung cross section, and $\bar{F}(E) = <nVF(E)>$  is the density-weighted mean electron flux spectrum ($e^{-}s^{-1}cm^{-2}keV^{-1}$). Following the thick{--}target model \citep[see][]{emslie_energy_2004} it can be shown that the mean electron flux spectrum is related to the injected rate spectrum $F_{0}(E_{0})$ via

 \begin{equation}\label{appc_eq:2}
 F_{0}(E_{0})~=~\frac{K}{A}\Big(\frac{\bar{F}(E)}{E^{2}}\Big[1-\frac{d~ln~\bar{F}}{d~ln~E}\Big]\Big)_{E=E_{0}}
 \end{equation}
where $A$ is the electron injection area and $K=2\pi~e^{4}\Lambda$ where $\Lambda$ is the Columb logarithm. The corresponding injected energy is given by

\begin{align}\label{appc_eq:3}
\Delta~U_e~&=~A~\Delta t~\int_{E_{c}}^{\infty}~E_{0}F_{0}(E_{0})~dE_{0} \nonumber \\
&=~K~\Delta t~\int_{E_{c}}^{\infty}E_{0}\Big(\frac{\bar{F}(E_{0})}{E_{0}^{2}}\Big[1-\frac{d~ln~\bar{F}(E_{0})}{d~ln~E_{0}}\Big]\Big)~dE_{0}
\end{align} 
where the injection area in Eqn.~\ref{appc_eq:3} cancels with Eqn.~\ref{appc_eq:2}. Following \cite{2019ApJ...871..225K} the integrand in Eqn.~\ref{appc_eq:3} can be directly connected to the injected electron rate spectrum,

\begin{align}
&~K\Big[\frac{\bar{F}(E)}{E^{2}}\Big(1-\frac{d~ln~\bar{F}(E)}{d~ln~E}\Big)\Big]_{E=E_{0}} \nonumber \\
&=~-K\Big[-\frac{1}{E^{2}}\bar{F}(E)+\frac{1}{E}\frac{d\bar{F}(E)}{dE}\Big]_{E=E_{0}} \nonumber \\
&=~-K\Big[\frac{d}{dE}\Big(\frac{\bar{F}(E)}{E}\Big)\Big]_{E=E_{0}}~=~\dot{N}(E_{0})
\end{align}

The injected electron rate spectrum is also a power law of the form $\dot{N}(E)~=~\dot{N_{0}}\frac{\delta-1}{E_c}\Big(\frac{E}{E_c}\Big)^{-\delta}$ \citep{brown71}. So the injected energy reduces to

\begin{equation}
\Delta~U_e~=~\Delta t~\int_{E_{c}}^{\infty}E_{0}~\dot{N}(E_{0})dE_{0}~=~\Delta t~\Big(\frac{\delta-1}{\delta-2}\Big)\dot{N_{0}}E_{c}
\end{equation}
All of these parameters are directly constrained from the hard X-ray spectrum.

The cumulative nonthermal energy released up to time $t$ is obtained by summing the contributions from all fitting intervals:

\begin{equation}
U_e(t)
=
\sum_i \Delta U_{e,i}.
\label{eq:C8}
\end{equation}

\bibliography{mybib}{}

@ARTICLE{TriBC_2004,
       author = {{Tripathi}, D. and {Bothmer}, V. and {Cremades}, H.},
        title = "{The basic characteristics of EUV post-eruptive arcades and their role as tracers of coronal mass ejection source regions}",
      journal = {\aap},
         year = 2004,
        month = jul,
       volume = {422},
        pages = {337-349},
          doi = {10.1051/0004-6361:20035815},
       adsurl = {https://ui.adsabs.harvard.edu/abs/2004A&A...422..337T}
}

@ARTICLE{longcope22,
       author = {{Longcope}, Dana and {Qiu}, Jiong},
        title = "{Implications of High-density, High-temperature Ridges Observed in Some Two-ribbon Flares}",
      journal = {\apj},
         year = 2022,
        month = dec,
       volume = {941},
       number = {2},
          eid = {160},
        pages = {160},
          doi = {10.3847/1538-4357/aca29a},
       adsurl = {https://ui.adsabs.harvard.edu/abs/2022ApJ...941..160L}
}

@ARTICLE{hannah&kontar12,
       author = {{Hannah}, I.~G. and {Kontar}, E.~P.},
        title = "{Differential emission measures from the regularized inversion of Hinode and SDO data}",
      journal = {\aap},
         year = 2012,
        month = mar,
       volume = {539},
          eid = {A146},
        pages = {A146},
          doi = {10.1051/0004-6361/201117576},
archivePrefix = {arXiv},
       eprint = {1201.2642},
 primaryClass = {astro-ph.SR},
       adsurl = {https://ui.adsabs.harvard.edu/abs/2012A&A...539A.146H}
}

@ARTICLE{emslie12,
       author = {{Emslie}, A.~G. and {Dennis}, B.~R. and {Shih}, A.~Y. and {Chamberlin}, P.~C. and {Mewaldt}, R.~A. and {Moore}, C.~S. and {Share}, G.~H. and {Vourlidas}, A. and {Welsch}, B.~T.},
        title = "{Global Energetics of Thirty-eight Large Solar Eruptive Events}",
      journal = {\apj},
         year = 2012,
        month = nov,
       volume = {759},
       number = {1},
          eid = {71},
        pages = {71},
          doi = {10.1088/0004-637X/759/1/71},
archivePrefix = {arXiv},
       eprint = {1209.2654},
 primaryClass = {astro-ph.SR},
       adsurl = {https://ui.adsabs.harvard.edu/abs/2012ApJ...759...71E}
}

@ARTICLE{ash17,
       author = {{Aschwanden}, Markus J. and {Caspi}, Amir and {Cohen}, Christina M.~S. and {Holman}, Gordon and {Jing}, Ju and {Kretzschmar}, Matthieu and {Kontar}, Eduard P. and {McTiernan}, James M. and {Mewaldt}, Richard A. and {O'Flannagain}, Aidan and {Richardson}, Ian G. and {Ryan}, Daniel and {Warren}, Harry P. and {Xu}, Yan},
        title = "{Global Energetics of Solar Flares. V. Energy Closure in Flares and Coronal Mass Ejections}",
      journal = {\apj},
         year = 2017,
        month = feb,
       volume = {836},
       number = {1},
          eid = {17},
        pages = {17},
          doi = {10.3847/1538-4357/836/1/17},
archivePrefix = {arXiv},
       eprint = {1701.01176},
 primaryClass = {astro-ph.SR},
       adsurl = {https://ui.adsabs.harvard.edu/abs/2017ApJ...836...17A}
}

@ARTICLE{fletcher11,
       author = {{Fletcher}, L. and {Dennis}, B.~R. and {Hudson}, H.~S. and {Krucker}, S. and {Phillips}, K. and {Veronig}, A. and {Battaglia}, M. and {Bone}, L. and {Caspi}, A. and {Chen}, Q. and {Gallagher}, P. and {Grigis}, P.~T. and {Ji}, H. and {Liu}, W. and {Milligan}, R.~O. and {Temmer}, M.},
        title = "{An Observational Overview of Solar Flares}",
      journal = {\ssr},
         year = 2011,
        month = sep,
       volume = {159},
       number = {1-4},
        pages = {19-106},
          doi = {10.1007/s11214-010-9701-8},
archivePrefix = {arXiv},
       eprint = {1109.5932},
 primaryClass = {astro-ph.SR},
       adsurl = {https://ui.adsabs.harvard.edu/abs/2011SSRv..159...19F}
}

@ARTICLE{longcope11,
       author = {{Longcope}, D.~W. and {Guidoni}, S.~E.},
        title = "{A Model for the Origin of High Density in Looptop X-Ray Sources}",
      journal = {\apj},
         year = 2011,
        month = oct,
       volume = {740},
       number = {2},
          eid = {73},
        pages = {73},
          doi = {10.1088/0004-637X/740/2/73},
archivePrefix = {arXiv},
       eprint = {1107.2441},
 primaryClass = {astro-ph.SR},
       adsurl = {https://ui.adsabs.harvard.edu/abs/2011ApJ...740...73L}
}

@ARTICLE{stosire07,
       author = {{Stoiser}, S. and {Veronig}, A.~M. and {Aurass}, H. and {Hanslmeier}, A.},
        title = "{RHESSI Microflares: I. X-Ray Properties and Multiwavelength Characteristics}",
      journal = {\solphys},
         year = 2007,
        month = dec,
       volume = {246},
       number = {2},
        pages = {339-364},
          doi = {10.1007/s11207-007-9066-7},
       adsurl = {https://ui.adsabs.harvard.edu/abs/2007SoPh..246..339S}
}

@ARTICLE{inglis14,
       author = {{Inglis}, A.~R. and {Christe}, S.},
        title = "{Investigating the Differential Emission Measure and Energetics of Microflares with Combined SDO/AIA and RHESSI observations}",
      journal = {\apj},
         year = 2014,
        month = jul,
       volume = {789},
       number = {2},
          eid = {116},
        pages = {116},
          doi = {10.1088/0004-637X/789/2/116},
archivePrefix = {arXiv},
       eprint = {1405.5262},
 primaryClass = {astro-ph.SR},
       adsurl = {https://ui.adsabs.harvard.edu/abs/2014ApJ...789..116I}
}

@ARTICLE{warmuth16a,
       author = {{Warmuth}, A. and {Mann}, G.},
        title = "{Constraints on energy release in solar flares from RHESSI and GOES X-ray observations. I. Physical parameters and scalings}",
      journal = {\aap},
         year = 2016,
        month = apr,
       volume = {588},
          eid = {A115},
        pages = {A115},
          doi = {10.1051/0004-6361/201527474},
       adsurl = {https://ui.adsabs.harvard.edu/abs/2016A&A...588A.115W}
}

@ARTICLE{warmuth16b,
       author = {{Warmuth}, A. and {Mann}, G.},
        title = "{Constraints on energy release in solar flares from RHESSI and GOES X-ray observations. II. Energetics and energy partition}",
      journal = {\aap},
         year = 2016,
        month = apr,
       volume = {588},
          eid = {A116},
        pages = {A116},
          doi = {10.1051/0004-6361/201527475},
       adsurl = {https://ui.adsabs.harvard.edu/abs/2016A&A...588A.116W}
}

@article{serio91,
    title = {Dynamics of flaring loops. {I} - {Thermodynamic} decay scaling laws},
    volume = {241},
    issn = {0004-6361},
    url = {https://ui.adsabs.harvard.edu/abs/1991A&A...241..197S},
    urldate = {2025-07-12},
    journal = {Astronomy and Astrophysics},
    author = {Serio, S. and Reale, F. and Jakimiec, J. and Sylwester, B. and Sylwester, J.},
    month = jan,
    year = {1991},
    note = {ADS Bibcode: 1991A\&A...241..197S},
    pages = {197--202},
}

@ARTICLE{sdo,
       author = {{Pesnell}, W. Dean and {Thompson}, B.~J. and {Chamberlin}, P.~C.},
        title = "{The Solar Dynamics Observatory (SDO)}",
      journal = {\solphys},
         year = 2012,
        month = jan,
       volume = {275},
       number = {1-2},
        pages = {3-15},
          doi = {10.1007/s11207-011-9841-3},
       adsurl = {https://ui.adsabs.harvard.edu/abs/2012SoPh..275....3P}
}

@ARTICLE{aia,
       author = {{Lemen}, James R. and {Title}, Alan M. and {Akin}, David J. and {Boerner}, Paul F. and {Chou}, Catherine and {Drake}, Jerry F. and {Duncan}, Dexter W. and {Edwards}, Christopher G. and {Friedlaender}, Frank M. and {Heyman}, Gary F. and {Hurlburt}, Neal E. and {Katz}, Noah L. and {Kushner}, Gary D. and {Levay}, Michael and {Lindgren}, Russell W. and {Mathur}, Dnyanesh P. and {McFeaters}, Edward L. and {Mitchell}, Sarah and {Rehse}, Roger A. and {Schrijver}, Carolus J. and {Springer}, Larry A. and {Stern}, Robert A. and {Tarbell}, Theodore D. and {Wuelser}, Jean-Pierre and {Wolfson}, C. Jacob and {Yanari}, Carl and {Bookbinder}, Jay A. and {Cheimets}, Peter N. and {Caldwell}, David and {Deluca}, Edward E. and {Gates}, Richard and {Golub}, Leon and {Park}, Sang and {Podgorski}, William A. and {Bush}, Rock I. and {Scherrer}, Philip H. and {Gummin}, Mark A. and {Smith}, Peter and {Auker}, Gary and {Jerram}, Paul and {Pool}, Peter and {Soufli}, Regina and {Windt}, David L. and {Beardsley}, Sarah and {Clapp}, Matthew and {Lang}, James and {Waltham}, Nicholas},
        title = "{The Atmospheric Imaging Assembly (AIA) on the Solar Dynamics Observatory (SDO)}",
      journal = {\solphys},
         year = 2012,
        month = jan,
       volume = {275},
       number = {1-2},
        pages = {17-40},
          doi = {10.1007/s11207-011-9776-8},
       adsurl = {https://ui.adsabs.harvard.edu/abs/2012SoPh..275...17L}
}

@ARTICLE{suvi,
       author = {{Darnel}, Jonathan M. and {Seaton}, Daniel B. and {Bethge}, Christian and {Rachmeler}, Laurel and {Jarvis}, Alison and {Hill}, Steven M. and {Peck}, Courtney L. and {Hughes}, J. Marcus and {Shapiro}, Jason and {Riley}, Allyssa and {Vasudevan}, Gopal and {Shing}, Lawrence and {Koener}, George and {Edwards}, Chris and {Mathur}, Dnyanesh and {Timothy}, Shelbe},
        title = "{The GOES-R Solar UltraViolet Imager}",
      journal = {Space Weather},
         year = 2022,
        month = apr,
       volume = {20},
       number = {4},
          eid = {e2022SW003044},
        pages = {e2022SW003044},
          doi = {10.1029/2022SW003044},
       adsurl = {https://ui.adsabs.harvard.edu/abs/2022SpWea..2003044D}
}

@ARTICLE{so,
       author = {{M{\"u}ller}, D. and {St. Cyr}, O.~C. and {Zouganelis}, I. and {Gilbert}, H.~R. and {Marsden}, R. and {Nieves-Chinchilla}, T. and {Antonucci}, E. and {Auch{\`e}re}, F. and {Berghmans}, D. and {Horbury}, T.~S. and {Howard}, R.~A. and {Krucker}, S. and {Maksimovic}, M. and {Owen}, C.~J. and {Rochus}, P. and {Rodriguez-Pacheco}, J. and {Romoli}, M. and {Solanki}, S.~K. and {Bruno}, R. and {Carlsson}, M. and {Fludra}, A. and {Harra}, L. and {Hassler}, D.~M. and {Livi}, S. and {Louarn}, P. and {Peter}, H. and {Sch{\"u}hle}, U. and {Teriaca}, L. and {del Toro Iniesta}, J.~C. and {Wimmer-Schweingruber}, R.~F. and {Marsch}, E. and {Velli}, M. and {De Groof}, A. and {Walsh}, A. and {Williams}, D.},
        title = "{The Solar Orbiter mission. Science overview}",
      journal = {\aap},
         year = 2020,
        month = oct,
       volume = {642},
          eid = {A1},
        pages = {A1},
          doi = {10.1051/0004-6361/202038467},
archivePrefix = {arXiv},
       eprint = {2009.00861},
 primaryClass = {astro-ph.SR},
       adsurl = {https://ui.adsabs.harvard.edu/abs/2020A&A...642A...1M}
}

@ARTICLE{stix,
       author = {{Krucker}, S{\"a}m and {Hurford}, G.~J. and {Grimm}, O. and {K{\"o}gl}, S. and {Gr{\"o}belbauer}, H. -P. and {Etesi}, L. and {Casadei}, D. and {Csillaghy}, A. and {Benz}, A.~O. and {Arnold}, N.~G. and {Molendini}, F. and {Orleanski}, P. and {Schori}, D. and {Xiao}, H. and {Kuhar}, M. and {Hochmuth}, N. and {Felix}, S. and {Schramka}, F. and {Marcin}, S. and {Kobler}, S. and {Iseli}, L. and {Dreier}, M. and {Wiehl}, H.~J. and {Kleint}, L. and {Battaglia}, M. and {Lastufka}, E. and {Sathiapal}, H. and {Lapadula}, K. and {Bednarzik}, M. and {Birrer}, G. and {Stutz}, St. and {Wild}, Ch. and {Marone}, F. and {Skup}, K.~R. and {Cichocki}, A. and {Ber}, K. and {Rutkowski}, K. and {Bujwan}, W. and {Juchnikowski}, G. and {Winkler}, M. and {Darmetko}, M. and {Michalska}, M. and {Seweryn}, K. and {Bia{\l}ek}, A. and {Osica}, P. and {Sylwester}, J. and {Kowalinski}, M. and {{\'S}cis{\l}owski}, D. and {Siarkowski}, M. and {St{\k{e}}{\'s}licki}, M. and {Mrozek}, T. and {Podg{\'o}rski}, P. and {Meuris}, A. and {Limousin}, O. and {Gevin}, O. and {Le Mer}, I. and {Brun}, S. and {Strugarek}, A. and {Vilmer}, N. and {Musset}, S. and {Maksimovi{\'c}}, M. and {F{\'a}rn{\'\i}k}, F. and {Koz{\'a}{\v{c}}ek}, Z. and {Ka{\v{s}}parov{\'a}}, J. and {Mann}, G. and {{\"O}nel}, H. and {Warmuth}, A. and {Rendtel}, J. and {Anderson}, J. and {Bauer}, S. and {Dionies}, F. and {Paschke}, J. and {Pl{\"u}schke}, D. and {Woche}, M. and {Schuller}, F. and {Veronig}, A.~M. and {Dickson}, E.~C.~M. and {Gallagher}, P.~T. and {Maloney}, S.~A. and {Bloomfield}, D.~S. and {Piana}, M. and {Massone}, A.~M. and {Benvenuto}, F. and {Massa}, P. and {Schwartz}, R.~A. and {Dennis}, B.~R. and {van Beek}, H.~F. and {Rodr{\'\i}guez-Pacheco}, J. and {Lin}, R.~P.},
        title = "{The Spectrometer/Telescope for Imaging X-rays (STIX)}",
      journal = {\aap},
         year = 2020,
        month = oct,
       volume = {642},
          eid = {A15},
        pages = {A15},
          doi = {10.1051/0004-6361/201937362},
       adsurl = {https://ui.adsabs.harvard.edu/abs/2020A&A...642A..15K}
}

@INCOLLECTION{stix1,
       author = {{Hayes}, Laura A. and {Musset}, Sophie and {M{\"u}ller}, Daniel and {Krucker}, S{\"a}m},
        title = "{The Spectrometer Telescope for Imaging X-Rays (STIX) on Solar Orbiter}",
    booktitle = {Handbook of X-ray and Gamma-ray Astrophysics},
         year = 2022,
          eid = {96},
        pages = {96},
          doi = {10.1007/978-981-16-4544-0_168-1},
       adsurl = {https://ui.adsabs.harvard.edu/abs/2022hxga.book...96H}
}

@ARTICLE{xrt,
       author = {{Golub}, L. and {DeLuca}, E. and {Austin}, G. and {Bookbinder}, J. and {Caldwell}, D. and {Cheimets}, P. and {Cirtain}, J. and {Cosmo}, M. and {Reid}, P. and {Sette}, A. and {Weber}, M. and {Sakao}, T. and {Kano}, R. and {Shibasaki}, K. and {Hara}, H. and {Tsuneta}, S. and {Kumagai}, K. and {Tamura}, T. and {Shimojo}, M. and {McCracken}, J. and {Carpenter}, J. and {Haight}, H. and {Siler}, R. and {Wright}, E. and {Tucker}, J. and {Rutledge}, H. and {Barbera}, M. and {Peres}, G. and {Varisco}, S.},
        title = "{The X-Ray Telescope (XRT) for the Hinode Mission}",
      journal = {\solphys},
         year = 2007,
        month = jun,
       volume = {243},
       number = {1},
        pages = {63-86},
          doi = {10.1007/s11207-007-0182-1},
       adsurl = {https://ui.adsabs.harvard.edu/abs/2007SoPh..243...63G}
}

@ARTICLE{caspi10,
       author = {{Caspi}, A. and {Lin}, R.~P.},
        title = "{RHESSI Line and Continuum Observations of Super-hot Flare Plasma}",
      journal = {\apjl},
         year = 2010,
        month = dec,
       volume = {725},
       number = {2},
        pages = {L161-L166},
          doi = {10.1088/2041-8205/725/2/L161},
archivePrefix = {arXiv},
       eprint = {1105.2839},
 primaryClass = {astro-ph.SR},
       adsurl = {https://ui.adsabs.harvard.edu/abs/2010ApJ...725L.161C}
}

@ARTICLE{li23,
       author = {{Li}, Dong and {Warmuth}, Alexander and {Wang}, Jincheng and {Zhao}, Haisheng and {Lu}, Lei and {Zhang}, Qingmin and {Dresing}, Nina and {Vainio}, Rami and {Palmroos}, Christian and {Paassilta}, Miikka and {Fedeli}, Annamaria and {Dominique}, Marie},
        title = "{Global Energetics of Solar Powerful Events on 2017 September 6}",
      journal = {Research in Astronomy and Astrophysics},
         year = 2023,
        month = sep,
       volume = {23},
       number = {9},
          eid = {095017},
        pages = {095017},
          doi = {10.1088/1674-4527/acd592},
archivePrefix = {arXiv},
       eprint = {2305.00381},
 primaryClass = {astro-ph.SR},
       adsurl = {https://ui.adsabs.harvard.edu/abs/2023RAA....23i5017L}
}

@ARTICLE{hilarie05,
       author = {{Saint-Hilaire}, P. and {Benz}, A.~O.},
        title = "{Thermal and non-thermal energies of solar flares}",
      journal = {\aap},
         year = 2005,
        month = may,
       volume = {435},
       number = {2},
        pages = {743-752},
          doi = {10.1051/0004-6361:20041918},
       adsurl = {https://ui.adsabs.harvard.edu/abs/2005A&A...435..743S}
}

@ARTICLE{zhang19,
       author = {{Zhang}, Q.~M. and {Cheng}, J.~X. and {Feng}, L. and {Su}, Y. and {Lu}, L. and {Huang}, Y. and {Li}, D. and {Zhou}, T.~H. and {Chen}, J.~L.},
        title = "{Energy Partition in Two M-class Circular-ribbon Flares}",
      journal = {\apj},
         year = 2019,
        month = oct,
       volume = {883},
       number = {2},
          eid = {124},
        pages = {124},
          doi = {10.3847/1538-4357/ab3a52},
archivePrefix = {arXiv},
       eprint = {1908.02685},
 primaryClass = {astro-ph.SR},
       adsurl = {https://ui.adsabs.harvard.edu/abs/2019ApJ...883..124Z}
}

@ARTICLE{li18,
       author = {{Li}, Y. and {Xue}, J.~C. and {Ding}, M.~D. and {Cheng}, X. and {Su}, Y. and {Feng}, L. and {Hong}, J. and {Li}, H. and {Gan}, W.~Q.},
        title = "{Spectroscopic Observations of a Current Sheet in a Solar Flare}",
      journal = {\apjl},
         year = 2018,
        month = jan,
       volume = {853},
       number = {1},
          eid = {L15},
        pages = {L15},
          doi = {10.3847/2041-8213/aaa6c0},
archivePrefix = {arXiv},
       eprint = {1801.03631},
 primaryClass = {astro-ph.SR},
       adsurl = {https://ui.adsabs.harvard.edu/abs/2018ApJ...853L..15L}
}

@ARTICLE{seaton17,
       author = {{Seaton}, Daniel B. and {Bartz}, Allison E. and {Darnel}, Jonathan M.},
        title = "{Observations of the Formation, Development, and Structure of a Current Sheet in an Eruptive Solar Flare}",
      journal = {\apj},
         year = 2017,
        month = feb,
       volume = {835},
       number = {2},
          eid = {139},
        pages = {139},
          doi = {10.3847/1538-4357/835/2/139},
archivePrefix = {arXiv},
       eprint = {1610.06905},
 primaryClass = {astro-ph.SR},
       adsurl = {https://ui.adsabs.harvard.edu/abs/2017ApJ...835..139S}
}

@ARTICLE{savage10,
       author = {{Savage}, Sabrina L. and {McKenzie}, David E. and {Reeves}, Katharine K. and {Forbes}, Terry G. and {Longcope}, Dana W.},
        title = "{Reconnection Outflows and Current Sheet Observed with Hinode/XRT in the 2008 April 9 ``Cartwheel CME'' Flare}",
      journal = {\apj},
         year = 2010,
        month = oct,
       volume = {722},
       number = {1},
        pages = {329-342},
          doi = {10.1088/0004-637X/722/1/329},
archivePrefix = {arXiv},
       eprint = {1003.4758},
 primaryClass = {astro-ph.SR},
       adsurl = {https://ui.adsabs.harvard.edu/abs/2010ApJ...722..329S}
}

@ARTICLE{sunpy20,
  doi = {10.3847/1538-4357/ab4f7a},
  url = {https://iopscience.iop.org/article/10.3847/1538-4357/ab4f7a},
  author = {{The SunPy Community} and Barnes, Will T. and Bobra, Monica G. and Christe, Steven D. and Freij, Nabil and Hayes, Laura A. and Ireland, Jack and Mumford, Stuart and Perez-Suarez, David and Ryan, Daniel F. and Shih, Albert Y. and Chanda, Prateek and Glogowski, Kolja and Hewett, Russell and Hughitt, V. Keith and Hill, Andrew and Hiware, Kaustubh and Inglis, Andrew and Kirk, Michael S. F. and Konge, Sudarshan and Mason, James Paul and Maloney, Shane Anthony and Murray, Sophie A. and Panda, Asish and Park, Jongyeob and Pereira, Tiago M. D. and Reardon, Kevin and Savage, Sabrina and Sipőcz, Brigitta M. and Stansby, David and Jain, Yash and Taylor, Garrison and Yadav, Tannmay and Rajul and Dang, Trung Kien},
  title = {The SunPy Project: Open Source Development and Status of the Version 1.0 Core Package},
  journal = {The Astrophysical Journal},
  volume = {890},
  issue = {1},
  pages = {68-},
  publisher = {American Astronomical Society},
  year = {2020}
}

@software{sunpy_ver,
  author       = {Stuart J. Mumford and
                  Nabil Freij and
                  David Stansby and
                  Steven Christe and
                  Jack Ireland and
                  Florian Mayer and
                  Albert Y. Shih and
                  V. Keith Hughitt and
                  Daniel F. Ryan and
                  Simon Liedtke and
                  Laura Hayes and
                  David Pérez-Suárez and
                  Vishnunarayan K I. and
                  Will Barnes and
                  Pritish Chakraborty and
                  Andrew Inglis and
                  Punyaslok Pattnaik and
                  Brigitta Sipőcz and
                  Conor MacBride and
                  Rishabh Sharma and
                  Andrew Leonard and
                  Russell Hewett and
                  Alex Hamilton and
                  Abhijeet Manhas and
                  Asish Panda and
                  Matt Earnshaw and
                  Nitin Choudhary and
                  Ankit Kumar and
                  Raahul Singh and
                  Prateek Chanda and
                  Md Akramul Haque and
                  Michael S Kirk and
                  Michael Mueller and
                  Sudarshan Konge and
                  Rajul Srivastava and
                  Matt Wentzel-Long and
                  Yash Jain and
                  Samuel Bennett and
                  Ankit Baruah and
                  Quinn Arbolante and
                  Michael Charlton and
                  Shane Maloney and
                  Sashank Mishra and
                  Jeffrey Aaron Paul and
                  Akash Verma and
                  Nicky Chorley and
                  Aryan Chouhan and
                  Himanshu and
                  James Paul Mason and
                  Lazar Zivadinovic and
                  Sanskar Modi and
                  Yash Sharma and
                  Naman9639 and
                  Monica G. Bobra and
                  Jose Ivan Campos Rozo and
                  Larry Manley and
                  Kateryna Ivashkiv and
                  Timo Laitinen and
                  Agneet Chatterjee and
                  Johan Freiherr von Forstner and
                  Juanjo Bazán and
                  Kris Akira Stern and
                  Jan Gieseler and
                  John Evans and
                  Sarthak Jain and
                  Michael Malocha and
                  Sourav Ghosh and
                  Airmansmith97 and
                  Dominik Stańczak and
                  Rajiv Ranjan Singh and
                  Ruben De Visscher and
                  Shresth Verma and
                  SophieLemos and
                  Ankit Agrawal and
                  Arib Alam and
                  Dumindu Buddhika and
                  Himanshu Pathak and
                  Jai Ram Rideout and
                  Swapnil Sharma and
                  Jongyeob Park and
                  Matt Bates and
                  Alasdair Wilson and
                  Devansh Shukla and
                  Marius Giger and
                  Pankaj Mishra and
                  Deepankar Sharma and
                  Dhruv Goel and
                  Garrison Taylor and
                  Goran Cetusic and
                  Guntbert Reiter and
                  Jacob and
                  Mateo Inchaurrandieta and
                  Sally Dacie and
                  Sanjeev Dubey and
                  Arthur Eigenbrot and
                  Erik M. Bray and
                  Rutuja Surve and
                  Serge Zahniy and
                  Sudeep Sidhu and
                  Tomas Meszaros and
                  Utkarsh Parkhi and
                  William Russell and
                  Abhigyan Bose and
                  Abhishek Pandey and
                  Adrian Price-Whelan and
                  Amogh J and
                  André Chicrala and
                  Ankit and
                  Chloé Guennou and
                  Daniel D'Avella and
                  Daniel Williams and
                  Dipanshu Verma and
                  Jordan Ballew and
                  Krish Agrawal and
                  Nick Murphy and
                  Priyank Lodha and
                  Thomas Robitaille and
                  Tom Augspurger and
                  Yash Krishan and
                  honey and
                  neerajkulk and
                  Adwait Bhope and
                  Amarjit Singh Gaba and
                  Andrew Hill and
                  Benjamin Mampaey and
                  Bernhard M. Wiedemann and
                  Carlos Molina and
                  Daniel Garcia Briseno and
                  Duygu Keşkek and
                  Ishtyaq Habib and
                  Joseph Letts and
                  Karthikeyan Singaravelan and
                  Kritika Ranjan and
                  Noah Altunian and
                  Ole Streicher and
                  Reid Gomillion and
                  Samriddhi Agarwal and
                  Yash Kothari and
                  Yukie Nomiya and
                  mridulpandey and
                  Abigail L. Stevens and
                  Abijith B and
                  Abijith Bahuleyan and
                  Alex Kaszynski and
                  Alex W and
                  Ambar Mehrotra and
                  Andy Tang and
                  Anubhav Sinha and
                  Arfon Smith and
                  Arseniy Kustov and
                  Brandon Stone and
                  Chris Bard and
                  Emmanuel Arias and
                  Erik Tollerud and
                  Fionnlagh Mackenzie Dover and
                  Freek Verstringe and
                  Gulshan Kumar and
                  Harsh Mathur and
                  Igor Babuschkin and
                  James Calixto and
                  Jaylen Wimbish and
                  Jia Qing and
                  Juan Camilo Buitrago-Casas and
                  Kalpesh Krishna and
                  Kaustubh Chaudhari and
                  Kaustubh Hiware and
                  Koustav Ghosh and
                  MOULOUDI Mohamed Lyes and
                  Manas Mangaonkar and
                  Mark Cheung and
                  Matthew Mendero and
                  Megh Dedhia and
                  Mickaël Schoentgen and
                  Nakul Shahdadpuri and
                  Naveen Srinivasan and
                  Norbert G Gyenge and
                  Rajasekhar Reddy Mekala and
                  Ratul Das and
                  Rishabh Mishra and
                  Rohan Sharma and
                  Shashank Srikanth and
                  Shubham Jain and
                  Swapnil Kannojia and
                  Tannmay Yadav and
                  Tathagata Paul and
                  Tessa D. Wilkinson and
                  Thomas A Caswell and
                  Thomas Braccia and
                  Tiago M. D. Pereira and
                  Tim Gates and
                  Trung Kien Dang and
                  Varun Bankar and
                  William Jamieson and
                  Yudhik Agrawal and
                  platipo and
                  resakra and
                  tal66 and
                  yasintoda and
                  Raphael Attie and
                  Sophie A. Murray},
  title        = {SunPy},
  month        = apr,
  year         = 2023,
  publisher    = {Zenodo},
  version      = {v4.1.5},
  doi          = {10.5281/zenodo.7850372},
  url          = {https://doi.org/10.5281/zenodo.7850372}
}

@ARTICLE{massa20,
       author = {{Massa}, Paolo and {Schwartz}, Richard and {Tolbert}, A. Kim and {Massone}, Anna Maria and {Dennis}, Brian R. and {Piana}, Michele and {Benvenuto}, Federico},
        title = "{MEM\_GE: A New Maximum Entropy Method for Image Reconstruction from Solar X-Ray Visibilities}",
      journal = {\apj},
         year = 2020,
        month = may,
       volume = {894},
       number = {1},
          eid = {46},
        pages = {46},
          doi = {10.3847/1538-4357/ab8637},
archivePrefix = {arXiv},
       eprint = {2002.07921},
 primaryClass = {astro-ph.SR},
       adsurl = {https://ui.adsabs.harvard.edu/abs/2020ApJ...894...46M}
}

@Article{numpy,
 title         = {Array programming with {NumPy}},
 author        = {Charles R. Harris and K. Jarrod Millman and St{\'{e}}fan J.
                 van der Walt and Ralf Gommers and Pauli Virtanen and David
                 Cournapeau and Eric Wieser and Julian Taylor and Sebastian
                 Berg and Nathaniel J. Smith and Robert Kern and Matti Picus
                 and Stephan Hoyer and Marten H. van Kerkwijk and Matthew
                 Brett and Allan Haldane and Jaime Fern{\'{a}}ndez del
                 R{\'{i}}o and Mark Wiebe and Pearu Peterson and Pierre
                 G{\'{e}}rard-Marchant and Kevin Sheppard and Tyler Reddy and
                 Warren Weckesser and Hameer Abbasi and Christoph Gohlke and
                 Travis E. Oliphant},
 year          = {2020},
 month         = sep,
 journal       = {Nature},
 volume        = {585},
 number        = {7825},
 pages         = {357--362},
 doi           = {10.1038/s41586-020-2649-2},
 publisher     = {Springer Science and Business Media {LLC}},
 url           = {https://doi.org/10.1038/s41586-020-2649-2}
}

@ARTICLE{scipy,
  author  = {Virtanen, Pauli and Gommers, Ralf and Oliphant, Travis E. and
            Haberland, Matt and Reddy, Tyler and Cournapeau, David and
            Burovski, Evgeni and Peterson, Pearu and Weckesser, Warren and
            Bright, Jonathan and {van der Walt}, St{\'e}fan J. and
            Brett, Matthew and Wilson, Joshua and Millman, K. Jarrod and
            Mayorov, Nikolay and Nelson, Andrew R. J. and Jones, Eric and
            Kern, Robert and Larson, Eric and Carey, C J and
            Polat, {\.I}lhan and Feng, Yu and Moore, Eric W. and
            {VanderPlas}, Jake and Laxalde, Denis and Perktold, Josef and
            Cimrman, Robert and Henriksen, Ian and Quintero, E. A. and
            Harris, Charles R. and Archibald, Anne M. and
            Ribeiro, Ant{\^o}nio H. and Pedregosa, Fabian and
            {van Mulbregt}, Paul and {SciPy 1.0 Contributors}},
  title   = {{{SciPy} 1.0: Fundamental Algorithms for Scientific
            Computing in Python}},
  journal = {Nature Methods},
  year    = {2020},
  volume  = {17},
  pages   = {261--272},
  adsurl  = {https://rdcu.be/b08Wh},
  doi     = {10.1038/s41592-019-0686-2},
}

@Article{matpltolib,
  Author    = {Hunter, J. D.},
  Title     = {Matplotlib: A 2D graphics environment},
  Journal   = {Computing in Science \& Engineering},
  Volume    = {9},
  Number    = {3},
  Pages     = {90--95},
  publisher = {IEEE COMPUTER SOC},
  doi       = {10.1109/MCSE.2007.55},
  year      = 2007
}

@INPROCEEDINGS{xrs,
       author = {{Chamberlin}, Phillip C. and {Woods}, Thomas N. and {Eparvier}, Francis G. and {Jones}, Andrew R.},
        title = "{Next generation x-ray sensor (XRS) for the NOAA GOES-R satellite series}",
    booktitle = {Solar Physics and Space Weather Instrumentation III},
         year = 2009,
       editor = {{Fineschi}, Silvano and {Fennelly}, Judy A.},
       series = {Society of Photo-Optical Instrumentation Engineers (SPIE) Conference Series},
       volume = {7438},
        month = aug,
          eid = {743802},
        pages = {743802},
          doi = {10.1117/12.826807},
       adsurl = {https://ui.adsabs.harvard.edu/abs/2009SPIE.7438E..02C}
}

@ARTICLE{xie23,
       author = {{Xie}, Xiaoyan and {Reeves}, Katharine K.},
        title = "{Heating Effects of Supra-arcade Downflows on Plasma above Solar Flare Arcades}",
      journal = {\apj},
         year = 2023,
        month = jan,
       volume = {942},
       number = {1},
          eid = {28},
        pages = {28},
          doi = {10.3847/1538-4357/ac9f47},
       adsurl = {https://ui.adsabs.harvard.edu/abs/2023ApJ...942...28X}
}

@ARTICLE{cai22,
       author = {{Cai}, Qiangwei and {Ye}, Jing and {Feng}, Hengqiang and {Zhao}, Guoqing},
        title = "{Variations of the Plasma Environment Revealed by the Evolution of the Supra-arcade Fan in the 2017 September 10 Flare}",
      journal = {\apj},
         year = 2022,
        month = apr,
       volume = {929},
       number = {1},
          eid = {99},
        pages = {99},
          doi = {10.3847/1538-4357/ac5fa4},
       adsurl = {https://ui.adsabs.harvard.edu/abs/2022ApJ...929...99C}
}

@ARTICLE{chen17,
       author = {{Chen}, Xin and {Liu}, Rui and {Deng}, Na and {Wang}, Haimin},
        title = "{Thermodynamics of supra-arcade downflows in solar flares}",
      journal = {\aap},
         year = 2017,
        month = oct,
       volume = {606},
          eid = {A84},
        pages = {A84},
          doi = {10.1051/0004-6361/201629893},
archivePrefix = {arXiv},
       eprint = {1706.03452},
 primaryClass = {astro-ph.SR},
       adsurl = {https://ui.adsabs.harvard.edu/abs/2017A&A...606A..84C}
}

@ARTICLE{hanneman14,
       author = {{Hanneman}, Will J. and {Reeves}, Katharine K.},
        title = "{Thermal Structure of Current Sheets and Supra-arcade Downflows in the Solar Corona}",
      journal = {\apj},
         year = 2014,
        month = may,
       volume = {786},
       number = {2},
          eid = {95},
        pages = {95},
          doi = {10.1088/0004-637X/786/2/95},
       adsurl = {https://ui.adsabs.harvard.edu/abs/2014ApJ...786...95H}
}

@ARTICLE{warren18,
       author = {{Warren}, Harry P. and {Brooks}, David H. and {Ugarte-Urra}, Ignacio and {Reep}, Jeffrey W. and {Crump}, Nicholas A. and {Doschek}, George A.},
        title = "{Spectroscopic Observations of Current Sheet Formation and Evolution}",
      journal = {\apj},
         year = 2018,
        month = feb,
       volume = {854},
       number = {2},
          eid = {122},
        pages = {122},
          doi = {10.3847/1538-4357/aaa9b8},
archivePrefix = {arXiv},
       eprint = {1711.10826},
 primaryClass = {astro-ph.SR},
       adsurl = {https://ui.adsabs.harvard.edu/abs/2018ApJ...854..122W}
}

@ARTICLE{reeves17,
       author = {{Reeves}, Katharine K. and {Freed}, Michael S. and {McKenzie}, David E. and {Savage}, Sabrina L.},
        title = "{An Exploration of Heating Mechanisms in a Supra-arcade Plasma Sheet Formed after a Coronal Mass Ejection}",
      journal = {\apj},
         year = 2017,
        month = feb,
       volume = {836},
       number = {1},
          eid = {55},
        pages = {55},
          doi = {10.3847/1538-4357/836/1/55},
archivePrefix = {arXiv},
       eprint = {1701.03497},
 primaryClass = {astro-ph.SR},
       adsurl = {https://ui.adsabs.harvard.edu/abs/2017ApJ...836...55R}
}

@ARTICLE{reeves19,
       author = {{Reeves}, Katharine K. and {T{\"o}r{\"o}k}, Tibor and {Miki{\'c}}, Zoran and {Linker}, Jon and {Murphy}, Nicholas A.},
        title = "{Exploring Plasma Heating in the Current Sheet Region in a Three-dimensional Coronal Mass Ejection Simulation}",
      journal = {\apj},
         year = 2019,
        month = dec,
       volume = {887},
       number = {1},
          eid = {103},
        pages = {103},
          doi = {10.3847/1538-4357/ab4ce8},
archivePrefix = {arXiv},
       eprint = {1910.05386},
 primaryClass = {astro-ph.SR},
       adsurl = {https://ui.adsabs.harvard.edu/abs/2019ApJ...887..103R}
}

@INPROCEEDINGS{euvi,
       author = {{Wuelser}, Jean-Pierre and {Lemen}, James R. and {Tarbell}, Theodore D. and {Wolfson}, C.~J. and {Cannon}, Joseph C. and {Carpenter}, Brock A. and {Duncan}, Dexter W. and {Gradwohl}, Glenn S. and {Meyer}, Syndie B. and {Moore}, Augustus S. and {Navarro}, Rosemarie L. and {Pearson}, J.~D. and {Rossi}, George R. and {Springer}, Larry A. and {Howard}, Russell A. and {Moses}, John D. and {Newmark}, Jeffrey S. and {Delaboudiniere}, Jean-Pierre and {Artzner}, Guy E. and {Auchere}, Frederic and {Bougnet}, Marie and {Bouyries}, Philippe and {Bridou}, Francoise and {Clotaire}, Jean-Yves and {Colas}, Gerard and {Delmotte}, Franck and {Jerome}, Arnaud and {Lamare}, Michel and {Mercier}, Raymond and {Mullot}, Michel and {Ravet}, Marie-Francoise and {Song}, Xueyan and {Bothmer}, Volker and {Deutsch}, Werner},
        title = "{EUVI: the STEREO-SECCHI extreme ultraviolet imager}",
    booktitle = {Telescopes and Instrumentation for Solar Astrophysics},
         year = 2004,
       editor = {{Fineschi}, Silvano and {Gummin}, Mark A.},
       series = {Society of Photo-Optical Instrumentation Engineers (SPIE) Conference Series},
       volume = {5171},
        month = feb,
        pages = {111-122},
          doi = {10.1117/12.506877},
       adsurl = {https://ui.adsabs.harvard.edu/abs/2004SPIE.5171..111W}
}

@ARTICLE{stereo,
       author = {{Kaiser}, M.~L. and {Kucera}, T.~A. and {Davila}, J.~M. and {St. Cyr}, O.~C. and {Guhathakurta}, M. and {Christian}, E.},
        title = "{The STEREO Mission: An Introduction}",
      journal = {\ssr},
         year = 2008,
        month = apr,
       volume = {136},
       number = {1-4},
        pages = {5-16},
          doi = {10.1007/s11214-007-9277-0},
       adsurl = {https://ui.adsabs.harvard.edu/abs/2008SSRv..136....5K}
}

@ARTICLE{rhessi,
       author = {{Lin}, R.~P. and {Dennis}, B.~R. and {Hurford}, G.~J. and {Smith}, D.~M. and {Zehnder}, A. and {Harvey}, P.~R. and {Curtis}, D.~W. and {Pankow}, D. and {Turin}, P. and {Bester}, M. and {Csillaghy}, A. and {Lewis}, M. and {Madden}, N. and {van Beek}, H.~F. and {Appleby}, M. and {Raudorf}, T. and {McTiernan}, J. and {Ramaty}, R. and {Schmahl}, E. and {Schwartz}, R. and {Krucker}, S. and {Abiad}, R. and {Quinn}, T. and {Berg}, P. and {Hashii}, M. and {Sterling}, R. and {Jackson}, R. and {Pratt}, R. and {Campbell}, R.~D. and {Malone}, D. and {Landis}, D. and {Barrington-Leigh}, C.~P. and {Slassi-Sennou}, S. and {Cork}, C. and {Clark}, D. and {Amato}, D. and {Orwig}, L. and {Boyle}, R. and {Banks}, I.~S. and {Shirey}, K. and {Tolbert}, A.~K. and {Zarro}, D. and {Snow}, F. and {Thomsen}, K. and {Henneck}, R. and {Mchedlishvili}, A. and {Ming}, P. and {Fivian}, M. and {Jordan}, John and {Wanner}, Richard and {Crubb}, Jerry and {Preble}, J. and {Matranga}, M. and {Benz}, A. and {Hudson}, H. and {Canfield}, R.~C. and {Holman}, G.~D. and {Crannell}, C. and {Kosugi}, T. and {Emslie}, A.~G. and {Vilmer}, N. and {Brown}, J.~C. and {Johns-Krull}, C. and {Aschwanden}, M. and {Metcalf}, T. and {Conway}, A.},
        title = "{The Reuven Ramaty High-Energy Solar Spectroscopic Imager (RHESSI)}",
      journal = {\solphys},
         year = 2002,
        month = nov,
       volume = {210},
       number = {1},
        pages = {3-32},
          doi = {10.1023/A:1022428818870},
       adsurl = {https://ui.adsabs.harvard.edu/abs/2002SoPh..210....3L}
}

@ARTICLE{rtv78,
       author = {{Rosner}, R. and {Tucker}, W.~H. and {Vaiana}, G.~S.},
        title = "{Dynamics of the quiescent solar corona.}",
      journal = {\apj},
         year = 1978,
        month = mar,
       volume = {220},
        pages = {643-645},
          doi = {10.1086/155949},
       adsurl = {https://ui.adsabs.harvard.edu/abs/1978ApJ...220..643R}
}

@ARTICLE{chianti,
       author = {{Dere}, K.~P. and {Del Zanna}, G. and {Young}, P.~R. and {Landi}, E. and {Sutherland}, R.~S.},
        title = "{CHIANTI{\textemdash}An Atomic Database for Emission Lines. XV. Version 9, Improvements for the X-Ray Satellite Lines}",
      journal = {\apjs},
         year = 2019,
        month = apr,
       volume = {241},
       number = {2},
          eid = {22},
        pages = {22},
          doi = {10.3847/1538-4365/ab05cf},
archivePrefix = {arXiv},
       eprint = {1902.05019},
 primaryClass = {astro-ph.SR},
       adsurl = {https://ui.adsabs.harvard.edu/abs/2019ApJS..241...22D}
}

@ARTICLE{brown71,
       author = {{Brown}, John C.},
        title = "{The Deduction of Energy Spectra of Non-Thermal Electrons in Flares from the Observed Dynamic Spectra of Hard X-Ray Bursts}",
      journal = {\solphys},
         year = 1971,
        month = jul,
       volume = {18},
       number = {3},
        pages = {489-502},
          doi = {10.1007/BF00149070},
       adsurl = {https://ui.adsabs.harvard.edu/abs/1971SoPh...18..489B}
}

@ARTICLE{chianti1,
       author = {{Dere}, K.~P. and {Landi}, E. and {Mason}, H.~E. and {Monsignori Fossi}, B.~C. and {Young}, P.~R.},
        title = "{CHIANTI - an atomic database for emission lines}",
      journal = {\aaps},
         year = 1997,
        month = oct,
       volume = {125},
        pages = {149-173},
          doi = {10.1051/aas:1997368},
       adsurl = {https://ui.adsabs.harvard.edu/abs/1997A&AS..125..149D}
}

@ARTICLE{benz17,
       author = {{Benz}, Arnold O.},
        title = "{Flare Observations}",
      journal = {Living Reviews in Solar Physics},
         year = 2017,
        month = dec,
       volume = {14},
       number = {1},
          eid = {2},
        pages = {2},
          doi = {10.1007/s41116-016-0004-3},
       adsurl = {https://ui.adsabs.harvard.edu/abs/2017LRSP...14....2B}
}

@ARTICLE{fermi,
       author = {{Meegan}, Charles and {Lichti}, Giselher and {Bhat}, P.~N. and {Bissaldi}, Elisabetta and {Briggs}, Michael S. and {Connaughton}, Valerie and {Diehl}, Roland and {Fishman}, Gerald and {Greiner}, Jochen and {Hoover}, Andrew S. and {van der Horst}, Alexander J. and {von Kienlin}, Andreas and {Kippen}, R. Marc and {Kouveliotou}, Chryssa and {McBreen}, Sheila and {Paciesas}, W.~S. and {Preece}, Robert and {Steinle}, Helmut and {Wallace}, Mark S. and {Wilson}, Robert B. and {Wilson-Hodge}, Colleen},
        title = "{The Fermi Gamma-ray Burst Monitor}",
      journal = {\apj},
         year = 2009,
        month = sep,
       volume = {702},
       number = {1},
        pages = {791-804},
          doi = {10.1088/0004-637X/702/1/791},
archivePrefix = {arXiv},
       eprint = {0908.0450},
 primaryClass = {astro-ph.IM},
       adsurl = {https://ui.adsabs.harvard.edu/abs/2009ApJ...702..791M}
}

@ARTICLE{branon14,
       author = {{Brannon}, Sean and {Longcope}, Dana},
        title = "{Modeling Properties of Chromospheric Evaporation Driven by Thermal Conduction Fronts from Reconnection Shocks}",
      journal = {\apj},
         year = 2014,
        month = sep,
       volume = {792},
       number = {1},
          eid = {50},
        pages = {50},
          doi = {10.1088/0004-637X/792/1/50},
archivePrefix = {arXiv},
       eprint = {1408.1705},
 primaryClass = {astro-ph.SR},
       adsurl = {https://ui.adsabs.harvard.edu/abs/2014ApJ...792...50B}
}

@article{aiapy,
   doi = {10.21105/joss.02801},
   url = {https://doi.org/10.21105/joss.02801},
   year = {2020},
   publisher = {The Open Journal},
   volume = {5},
   number = {55},
   pages = {2801},
   author = {Will T. Barnes and Mark C. M. Cheung and Monica G. Bobra and Paul F. Boerner and Georgios Chintzoglou and Drew Leonard and Stuart J. Mumford and Nicholas Padmanabhan and Albert Y. Shih and Nina Shirman and David Stansby and Paul J. Wright},
   title = {aiapy: A Python Package for Analyzing Solar EUV Image Data from AIA},
   journal = {Journal of Open Source Software}
}

@ARTICLE{jvwr,
       author = {{M{\"u}ller}, D. and {Nicula}, B. and {Felix}, S. and {Verstringe}, F. and {Bourgoignie}, B. and {Csillaghy}, A. and {Berghmans}, D. and {Jiggens}, P. and {Garc{\'\i}a-Ortiz}, J.~P. and {Ireland}, J. and {Zahniy}, S. and {Fleck}, B.},
        title = "{JHelioviewer. Time-dependent 3D visualisation of solar and heliospheric data}",
      journal = {\aap},
         year = 2017,
        month = sep,
       volume = {606},
          eid = {A10},
        pages = {A10},
          doi = {10.1051/0004-6361/201730893},
archivePrefix = {arXiv},
       eprint = {1705.07628},
 primaryClass = {astro-ph.SR},
       adsurl = {https://ui.adsabs.harvard.edu/abs/2017A&A...606A..10M}
}

@article{warmuth_thermal-nonthermal_2020,
    title = {Thermal-nonthermal energy partition in solar flares derived from {X}-ray, {EUV}, and bolometric observations: {Discussion} of recent studies},
    volume = {644},
    copyright = {https://www.edpsciences.org/en/authors/copyright-and-licensing},
    issn = {0004-6361, 1432-0746},
    shorttitle = {Thermal-nonthermal energy partition in solar flares derived from {X}-ray, {EUV}, and bolometric observations},
    url = {https://www.aanda.org/10.1051/0004-6361/202039529},
    doi = {10.1051/0004-6361/202039529},
    urldate = {2025-10-03},
    journal = {Astronomy \& Astrophysics},
    author = {Warmuth, A. and Mann, G.},
    month = dec,
    year = {2020},
    pages = {A172},
}

@ARTICLE{2019ApJ...871..225K,
       author = {{Kontar}, Eduard P. and {Jeffrey}, Natasha L.~S. and {Emslie}, A. Gordon},
        title = "{Determination of the Total Accelerated Electron Rate and Power Using Solar Flare Hard X-Ray Spectra}",
      journal = {\apj},
         year = 2019,
        month = feb,
       volume = {871},
       number = {2},
          eid = {225},
        pages = {225},
          doi = {10.3847/1538-4357/aafad3},
archivePrefix = {arXiv},
       eprint = {1812.09474},
 primaryClass = {astro-ph.SR},
       adsurl = {https://ui.adsabs.harvard.edu/abs/2019ApJ...871..225K}
}

@article{reeves_energy_2026,
    title = {Energy {Evolution} from the {Chromosphere} to the {Heliosphere} in the 2021 {October} 28 {Solar} {Eruption}},
    volume = {1005},
    issn = {0004-637X, 1538-4357},
    url = {https://iopscience.iop.org/article/10.3847/1538-4357/ae6cf1},
    doi = {10.3847/1538-4357/ae6cf1},
    number = {1},
    urldate = {2026-07-28},
    journal = {The Astrophysical Journal},
    author = {Reeves, Katharine K. and Seaton, Daniel B. and Cattell, Cynthia and Chen 陈, Bin 彬 and David, Liam and Fraschetti, Federico and Giacalone, Joe and Hess, Phillip and Koval, Andriy and Longcope, Dana W. and Mondal, Surajit and Moore, Christopher S. and Musset, Sophie and Niembro, Tatiana and Pacheco, Daniel and Rivera, Yeimy J. and Roy, Soumya and Sun 孙, Xudong 旭东 and Tripathi, Durgesh and Trotta, Domenico and West, Matthew J. and Yu 余, Sijie 思捷 and Zhu, Chunming},
    month = jul,
    year = {2026},
    pages = {42},
}

@article{emslie_energy_2004,
    title = {Energy partition in two solar flare/{CME} events},
    volume = {109},
    copyright = {http://onlinelibrary.wiley.com/termsAndConditions\#vor},
    issn = {0148-0227},
    url = {https://agupubs.onlinelibrary.wiley.com/doi/10.1029/2004JA010571},
    doi = {10.1029/2004JA010571},
    language = {en},
    number = {A10},
    urldate = {2026-07-28},
    journal = {Journal of Geophysical Research: Space Physics},
    author = {Emslie, A. G. and Kucharek, H. and Dennis, B. R. and Gopalswamy, N. and Holman, G. D. and Share, G. H. and Vourlidas, A. and Forbes, T. G. and Gallagher, P. T. and Mason, G. M. and Metcalf, T. R. and Mewaldt, R. A. and Murphy, R. J. and Schwartz, R. A. and Zurbuchen, T. H.},
    month = oct,
    year = {2004},
    pages = {2004JA010571},
}
\bibliographystyle{aasjournal}

\end{document}